\documentclass[fleqn,usenatbib,useAMS]{mnras} 

\usepackage{amsmath,amssymb,graphicx,tikz,bm}

\providecommand{\second}{\mathrm{s}}
\providecommand{\parsec}{\mathrm{pc}}

\providecommand{\kilo}{\mathrm{k}}
\providecommand{\meter}{\mathrm{m}}

\providecommand{\e}[1]{\,\times 10^{#1}}
\providecommand{\Msol}{\rm M_{\odot}}

\renewcommand{\vec}[1]{\bm{#1}}

\providecommand{\jref}{j_\mathrm{ref}}

\usepackage{color}
\newcommand{\red}[1]{{\color{red}#1}}

\usepackage{acronym}
\newacro{GW}[GW]{gravitational wave}
\newacro{GWTC}[GWTC]{gravitational-wave transient catalog}
\newacro{GWTC6}[GWTC-6.0]{the fifth revision of the \ac{GWTC}}
\newacro{GWTC5}[GWTC-5.0]{the fifth revision of the \ac{GWTC}}
\newacro{GWTC4}[GWTC-4.0]{the fourth revision of the \ac{GWTC}}
\newacro{GWTC3}[GWTC-3]{the third revision of the \ac{GWTC}}
\newacro{GWTC2}[GWTC-2]{the second revision of the \ac{GWTC}}
\newacro{O5}[O5]{the fifth observing run}
\newacro{IR1}[IR1]{the intermediate run}
\newacro{O4c}[O4c]{the third part of the fourth observing run}
\newacro{O4b}[O4b]{the second part of the fourth observing run}
\newacro{O4a}[O4a]{the first part of the fourth observing run}
\newacro{O3}[O3]{the third observing run}
\newacro{O2}[O2]{the second observing run}
\newacro{O1}[O1]{the first observing run}
\newacro{FAR}[FAR]{false-alarm rate}
\newacro{PE}[PE]{parameter estimation}
\newacro{PSD}[PSD]{power spectral density}
\newacro{SNR}[SNR]{signal-to-noise ratio}
\newacro{DQ}[DQ]{data quality}
\newacro{BH}[BH]{black hole}
\newacro{NS}[NS]{neutron star}
\newacro{CBC}[CBC]{compact binary coalescence}
\newacro{NSBH}[NSBH]{neutron star-black hole binary}
\newacro{BBH}[BBH]{binary black hole}
\newacro{BNS}[BNS]{binary neutron star}
\newacro{LVK}[LVK]{LIGO--Virgo--KAGRA Collaboration}
\newacro{GWOSC}[GWOSC]{gravitational-wave open science centre}
\newacro{STFC}[STFC]{Science \& Technology Facilities Council}
\acrodef{BH}[BH]{black hole}
\acrodef{NS}[NS]{neutron star}
\acrodef{DCO}[DCO]{dark compact object}
\acrodef{LSST}[LSST]{Legacy Survey of Space and Time}
\acrodef{SKA}{Square Kilometre Array}
\acrodef{ISM}{interstellar medium}
\acrodef{TOA}{time-of-arrival}
\acrodefplural{TOA}[TOAs]{times-of-arrival}
\acrodef{SSB}[SSB]{Solar System barycentre}
\acrodef{LOS}[LOS]{line of sight}
\acrodef{DM}[DM]{dispersion measure}
\acrodef{PTA}[PTA]{pulsar timing array}
\acrodef{IPTA}[IPTA]{International Pulsar Timing Array}
\acrodef{GWB}[GWB]{gravitational-wave background}
\acrodef{MJD}[MJD]{Modified Julian Date}
\acrodef{MSP}[MSP]{millisecond pulsar}

\providecommand{\oddsthreshold}{100}
\makeatletter

\newcommand{\resultdef}[4]{\@namedef{result@#1@#2@#3}{#4}}
\newcommand{\resultget}[3]{\ifcsname result@#1@#2@#3\endcsname\csname result@#1@#2@#3\endcsname\else\red{??}\fi}
\makeatother

\newcommand{\Npsr}{52}
\newcommand{\Ntoa}{184\,246}
\newcommand{\Nbinary}{37}
\newcommand{\Tarray}{30.2}             % years, MJD 46025-57052

\newcommand{\gwbfixA}{-14.29}
\newcommand{\gwbfixg}{4.01}

\newcommand{\Jlim}[2]{\resultget{Jlim}{#1}{#2}}
\resultdef{Jlim}{joint}{med}{3.2}
\resultdef{Jlim}{joint}{best}{1.6}
\resultdef{Jlim}{joint}{worst}{5.2}
\resultdef{Jlim}{fixed}{med}{2.8}      % also the reference amplitude j_ref
\resultdef{Jlim}{fixed}{best}{1.5}
\resultdef{Jlim}{fixed}{worst}{4.2}

\newcommand{\Jlimpenalty}{14}          % joint/fixed median, per cent weaker
\newcommand{\Jlimskyratio}{3.2}        % joint worst/best
\newcommand{\Planetninefactor}{6}      % joint median / ninth-planet jerk at perihelion (5.2e-23)
\newcommand{\Pnearby}{3\times10^{-6}}  % (Dexcl{1}{100} / 10 pc)^3
\newcommand{\Mcrossslow}{0.2}          % crossover with Wang et al., Msun, 30 km/s
\newcommand{\Mcrossmid}{3}             %   100 km/s
\newcommand{\Mcrossfast}{70}           %   500 km/s

\newcommand{\Dexcl}[2]{\resultget{Dexcl}{#1}{#2}}
\resultdef{Dexcl}{0.1}{30}{0.044}  \resultdef{Dexcl}{0.1}{100}{0.066}  \resultdef{Dexcl}{0.1}{500}{0.11}
\resultdef{Dexcl}{1}{30}{0.095}    \resultdef{Dexcl}{1}{100}{0.14}     \resultdef{Dexcl}{1}{500}{0.24}
\resultdef{Dexcl}{10}{30}{0.20}    \resultdef{Dexcl}{10}{100}{0.30}    \resultdef{Dexcl}{10}{500}{0.52}
\resultdef{Dexcl}{100}{30}{0.44}   \resultdef{Dexcl}{100}{100}{0.66}   \resultdef{Dexcl}{100}{500}{1.1}

\newcommand{\Tarr}[2]{\resultget{Tarr}{#1}{#2}}
\resultdef{Tarr}{0.1}{30}{1\,400}  \resultdef{Tarr}{0.1}{100}{640}     \resultdef{Tarr}{0.1}{500}{220}
\resultdef{Tarr}{1}{30}{3\,100}    \resultdef{Tarr}{1}{100}{1\,400}    \resultdef{Tarr}{1}{500}{470}
\resultdef{Tarr}{10}{30}{6\,700}   \resultdef{Tarr}{10}{100}{3\,000}   \resultdef{Tarr}{10}{500}{1\,000}
\resultdef{Tarr}{100}{30}{14\,000} \resultdef{Tarr}{100}{100}{6\,400}  \resultdef{Tarr}{100}{500}{2\,200}

\newcommand{\lnBfixed}{-6.1}

\newcommand{\lnBcal}{1.85}             % fixed noise (jerk-search-jointcp), false-alarm probability 1e-3
\newcommand{\lnBodds}{4.6}             % ln(\oddsthreshold), set in paper.tex
\newcommand{\FAPodds}{7\times10^{-5}}

\newcommand{\Pdet}{90}                 % detection probability, per cent
\newcommand{\Dhor}[1]{\resultget{Dhor}{#1}{joint}}
\newcommand{\Thor}[1]{\resultget{Thor}{#1}{joint}}
\resultdef{Dhor}{odds}{joint}{0.098}
\resultdef{Dhor}{cal}{joint}{0.105}
\resultdef{Thor}{odds}{joint}{960}
\resultdef{Thor}{cal}{joint}{1\,000}

\title[The nearest objects to the Solar System]{Alone in the dark? A pulsar-timing limit on the nearest objects to the Solar System}

\author[D.~Williams et al.]{Daniel Williams\thanks{Contact e-mail: \href{mailto:daniel.williams@glasgow.ac.uk}{daniel.williams@glasgow.ac.uk}}$^{1}$, Graham Woan$^{1}$, Norman Gray$^{2}$\\$^{1}$Institute for Gravitational Research, School of Physics and Astronomy, University of Glasgow, G12 8QQ, United Kingdom.\\$^{2}$ School of Physics and Astronomy, University of Glasgow, G12 8QQ, United Kingdom.}
\date{Last updated \today}

\pubyear{2026}

\begin{document}
\label{firstpage}
\pagerange{\pageref{firstpage}--\pageref{lastpage}}
\maketitle

\begin{abstract}

  How close could a dark compact object, such as a black hole or neutron star with no detectable emission, be to the Solar System without it being detected?
  Directly detecting a black hole is unlikely, while luminous neutron stars constitute only a fraction of the overall population.
  Indirect methods exist, but microlensing and astrometry are sensitive only along particular lines of sight, while limits from planetary ephemerides and pulsar accelerations cover the surrounding volume but are not sensitive to the motion of a distant object.
  As an object passes close to the Solar System it will cause the Solar System barycentre to accelerate; the rate of change of this acceleration will imprint a signal in pulsar timing observations.
  We show how a compact object moving in proximity to the Solar System affects the timing measurements of a pulsar timing array, and develop a Bayesian inference approach by which this effect might be detected.
  We analyse \Npsr{} pulsars from the second data release of the International Pulsar Timing Array, and find no evidence for a signal from a nearby unknown object.
  As a result we exclude, at 95\% credibility, a $1\,M_\odot$ object approaching with an inward radial speed of $100\,\mathrm{km\,s^{-1}}$ within $\Dexcl{1}{100}\,\mathrm{pc}$.
  A data set of equal sensitivity would detect such an object approaching from $\Pdet\%$ of directions once it came within $\Dhor{odds}$--$\Dhor{cal}\,\mathrm{pc}$, around $\Thor{cal}$ years before it could reach us.
\end{abstract}


\section{Introduction}
\label{sec:introduction}
The possibility that a dark object might exist in the vicinity of the Earth has long been an inspiration to both astronomers and science-fiction writers.
One early example of a sustained effort to find such an object was the search for a so-called ``Planet X'' by Percival Lowell in the early 20th century, which resulted in the discovery of Pluto~\citep{tombaugh_search_1946}.
In the 1980s it was proposed that the Sun has a companion, such as a brown dwarf, on a highly elliptical orbit~\citep{davis_extinction_1984,whitmire_periodic_1984}, which would produce periodic ``comet showers'' and so explain a postulated periodicity in mass extinctions~\citep{raup_periodicity_1984}, an idea taken up by Isaac Asimov in his novel \emph{Nemesis}~\citep{novel-nemesis}.
Fred Hoyle's novel \emph{The Black Cloud}~\citep{hoyle_black_1957} imagined instead a visitor: a mass of gas discovered only a short time before it arrives in the Solar System.

The idea of periodic extinctions has since fallen out of favour, and comprehensive surveys have substantially narrowed the possibility of an undiscovered companion~\citep{luhman_search_2014,malkov_gaia_2023}.
``Visitors'' to the Solar System, however, are real.
Three interstellar objects have now been observed passing through the Solar System: 1I/`Oumuamua~\citep{mpec2017-u181,2017Natur.552..378M}, 2I/Borisov~\citep{borisov_discovery_2021,jewitt_interstellar_2023}, and 3I/ATLAS~\citep{seligman_discovery_2025}.
Stars are also known to have passed close by.
One appears to have passed within $0.8\,\text{ly}$ of the Sun around $70\,000$ years ago~\citep{mamajek_closest_2015}, and data from \textit{Gaia} imply that a star passes within $1\,\parsec$ about once every $50\,000$ years~\citep{bailerjones_encounters_2018}.
Such encounters can perturb the Oort cloud, sending comets into the inner Solar System~\citep{1981AJ.....86.1730H}.

An object which emits no detectable light could make a similar approach unnoticed.
This paper asks: \emph{how close could such an object be to the Earth without our having noticed it?}
We refer to a compact object with no detectable emission as a \acf{DCO}; the most likely are \acp{NS} and \acp{BH}, although speculative exotic compact objects would also qualify.
Models based on stellar evolution predict around $10^8$ to $10^9$ compact remnants in the Galaxy, among $\sim 10^{11}$ stars~\citep{samland_modeling_1998,sartore_neutron_2010,olejak_catalog_2020,sweeney_underworld_2022}.
If their spatial distributions were similar, the nearest compact object would be around 5--10 times further away than the nearest star, at around $10\,\parsec$ to $20\,\parsec$.
While imprecise, this argument suggests that close encounters between the Solar System and a \ac{DCO} are possible, if very rare.

Finding such an object would be difficult.
A \ac{BH} is visible only if its surroundings permit it to accrete matter~\citep{2002MNRAS.334..553A,tsuna_radio_2019,murchikova_observability_2025}, while an old \ac{NS} may be too cool and faint to be seen~\citep{1991A&A...241..107T,2000PASP..112..297T}.
Gravitational methods do not rely on emission, and microlensing has revealed an isolated \ac{BH}~\citep{sahu_isolated_2022}, whose mass was at first disputed~\citep{lam_isolated_2022,mroz_systematic_2022} but which a reanalysis confirms to be a \ac{BH}~\citep{lam_reanalysis_2023}.
However, microlensing and astrometry probe only particular lines of sight.
Planetary ephemerides respond to the tidal field of a nearby mass, and so constrain unseen bodies in the surrounding volume~\citep{fienga_new_2020}.

The fourth \textit{Gaia} data release, which is based on 66 months of observations and includes individual astrometric measurements~\citep{hernandez_dr4_astrometry_2026}, allows these methods to be much more effective.
Its first catalogue of microlensing events combining photometry and astrometry provides mass estimates for 192 lenses, among them 17 candidates in the \ac{NS} mass range and 11 in the \ac{BH} mass range~\citep{wyrzykowski_dr4_microlensing_2026}.
These classifications are provisional, as mass alone does not show that a lens is dark.
The nearest of the \ac{NS}-mass candidates is about $400\,\parsec$ away.

The orbits of luminous stars reveal 26 high-confidence candidates for binaries containing a dark \ac{BH}.
The closest lies around $200\,\parsec$ from the Solar System, with a white-dwarf companion~\citep{gaia_dr4_blackholes_2026}.
The data release is also predicted to contain $\sim100$ to several thousand  binaries with a \ac{NS} and a detectable luminous companion~\citep{chawla_neutronstar_2026}.
Accelerations and jerks have also been fitted to the motions of individual stars within $10\,\parsec$ to find unseen companions~\citep{gaia_dr4_neareststars_2026}.
All of these require either a luminous companion or a background source, and so none of them is able to reveal an isolated dark object which happens to have neither.

A nearby mass will pull on the Solar System itself.
The resulting acceleration of the \ac{SSB} changes the observed arrival times of pulses from every pulsar, wherever the mass lies on the sky.
A constant acceleration cannot be separated from a pulsar's own spin-down, but a moving object produces a changing acceleration, whose rate of change we call the \ac{SSB} jerk.
This leaves a signal in the timing residuals which grows as the cube of time, with an amplitude that varies as a dipole across the sky.
An array of pulsars can therefore measure all three components of the \ac{SSB} jerk.

The acceleration of the \ac{SSB} has been measured using binary pulsars, whose orbital period derivatives can be predicted, separating the effect of the observer's motion~\citep{zakamska_constraints_2005,2008ApJ...679..675V,deller_extremely_2008}.
\citet{zakamska_constraints_2005} combined such measurements with those of other astronomical clocks to constrain the mass and distance of an unseen companion of the Sun.
\citet{wang_binary_2026} recently combined 26 binaries to reconstruct the acceleration of the Solar System in three dimensions, excluding a $1\,\Msol$ point mass within $0.12\,\parsec$ over half the sky.
This assumes a source which is effectively static, so it constrains neither the speed of an object nor whether it is approaching.
The acceleration of the \ac{SSB} is also seen astrometrically, as a pattern in the proper motions of quasars: \textit{Gaia} has measured this to be $(2.32\pm0.16)\times10^{-10}\,\meter\,\second^{-2}$, consistent with the expected Galactic acceleration~\citep{klioner_acceleration_2021}, and this pattern visibly dominates the proper motions of quasars in the fourth data release~\citep[sect.~7.5]{hernandez_dr4_astrometry_2026}.
Similar measurements probe the gravitational field of the Galaxy~\citep{chakrabarti_measurement_2021,phillips_accelerometry_2021,moran_map_2024,donlon_empirical_2025}, and possible dark matter sub-halos near the Sun~\citep{chakrabarti_subhalo_2026}, although such detections are challenging~\citep{wang_subhalo_2026}.

Pulsar timing has also been proposed as a probe of moving objects, including primordial \acp{BH} and dark matter substructure~\citep{siegel_probing_2007,seto_searching_2007,ramani_observability_2020,lee_probing_2021}.
\citet{kashiyama_enhanced_2012} considered the impulse which a passing \ac{BH} gives to the Earth or a pulsar, and \citet{jennings_detecting_2020} the timing signal from the reflex motion of a pulsar, or of the Solar System, when an interstellar object passes close to it.
\citet{dror_pulsar_2019} derived the signals of transiting compact objects and projected the sensitivity of \acfp{PTA} to populations of them; in the limit of a slowly changing signal, the Earth term has the dependence on mass, distance and velocity of the jerk considered here.
\citet{dey_scattering_2026} searched the NANOGrav 15-year data for objects scattering off pulsars, and found none.

Bound bodies have been studied too.
\citet{guo_dynamical_2018} developed a Bayesian search of \ac{PTA} data for unknown objects on Keplerian orbits, whose sensitivity at long periods comes from the cubic term left after fitting the spin parameters, and planetary ephemerides constrain the position of a ninth planet~\citep{fienga_constraints_2016,fienga_new_2020}.
\citet{caballero_studying_2018} applied this method to the first data release of the \ac{IPTA}, finding no unmodelled object, and placed upper limits on the masses of bodies on Keplerian orbits with semi-major axes up to $60$~au.
The jerk also appears in the second derivative of a pulsar's spin frequency~\citep{liu_second_2018,liu_noise_2019}.
\citet{taylor_planetnine_2026} related the acceleration, jerk and snap of the \ac{SSB} to the orbit of a distant planet to constrain errors in the masses of Uranus and Neptune.

We present a search for a single \ac{SSB} jerk directly in the \acp{TOA} of a \ac{PTA}, fitted jointly with the noise of every pulsar, as a means of identifying objects close to the Solar System which need not be gravitationally bound to it.

We apply this to \Npsr{} pulsars from the second data release of the \ac{IPTA}, and obtain limits in every direction on the distance of an object of given mass and speed.
In section~\ref{sec:pulsar-timing} we derive the signal, and we describe the data and required reduction for our search in section~\ref{sec:data}.
In section~\ref{sec:array} we introduce a form of the search where the noise for each pulsar is treated as fixed in the search, and then extend this to joint sampling of noise and signal in section~\ref{sec:joint}.
In section~\ref{sec:results} we present our results: limits on how close a compact object with various masses and speeds could be. We discuss some known limitations of the method in section~\ref{sec:limitations}.

\section{Pulsar timing}
\label{sec:pulsar-timing}

The rotation rates of \acp{MSP} are sufficiently regular to rival the long-term stability of terrestrial atomic clocks~\citep{foster_constructing_1990,2009MNRAS.400..951V}.
The \acp{TOA} of pulses at an observatory, $t_\mathrm{obs}$, are recorded with reference to a (generally co-located) clock.
Although the times between pulses will vary as the observatory moves about the \ac{SSB}, this variation can be accounted for with good knowledge of the sky position of the pulsar, and the positions and masses of objects within the Solar System.
The effect of inaccuracies in this correction is explored in \citet{vallisneri_modeling_2020}, and such uncertainties can produce correlated residuals between the timing model and the observed \acp{TOA} with amplitudes of $\sim 100$\,ns.
These have periodic signatures tied to planetary orbital periods, so those with periods much shorter than the data span are distinct from the effects on long-timescale observations.
The orbital periods of Jupiter (around $12\,\mathrm{yr}$) and Saturn (about $29\,\mathrm{yr}$), however, are comparable to the span over which \acp{TOA} are available.
Effects such as these enable pulsar timing to measure the mass of objects within the Solar System, a feature of this field which is explored in \citet{caballero_studying_2018} and \citet{champion_measuring_2010}.

In this section, we will assume we are observing a distant pulsar, and that these known Solar System corrections have been applied.
For simplicity the derivation below describes an isolated pulsar, whose pulses can be treated as originating in an inertial frame.
Many of the pulsars for which \acp{TOA} are available (\Nbinary{} of \Npsr{} in the data we use in this paper) are in binary systems; however, the parameters describing their orbits are part of the timing model, and are fitted and marginalised over with the rest of it.

A simple pulsar timing analysis models the expected \acp{TOA}, accounting for the rotation frequency and spin-down rate of the pulsar, as
\begin{equation}
  t_\mathrm{pulse}(N) = t_0 + \frac{N}{\nu_0} - \frac{\dot{\nu}_0 N^2}{2 \nu_0^3}, \label{eq:pulsar-toa}
\end{equation}
where $N$ is the pulse number, counted from a reference epoch $t_0$, and $\nu_0$ and $\dot{\nu}_0$ are the pulsar rotation frequency and its time derivative at $t_0$.
The timing residuals, $\delta t(t)$, are then
\begin{equation}
  \delta t(t) = t_\mathrm{obs,ssb} - t_\mathrm{pulse} \label{eq:pulsar-residual},
\end{equation}
where $t_\mathrm{obs,ssb}$ are the observed times of arrival with the effects of the observer's motion in the Solar System removed, as if they had been observed at the \ac{SSB}.

Both $\nu_0$ and $\dot\nu_0$ are fitted from the data, so effects on the timing beyond those which are linear and quadratic in time will appear in the residuals.
This can include noise in the measurement itself, intrinsic timing-noise variation in the pulsar's rotation, variations in the \ac{DM} of the signal over time, or relativistic effects on the signal during its propagation~\citep{shaifullah_pulsar_2025}.

Intrinsic variations are generally smallest in \acp{MSP}~\citep{shannon_assessing_2010}.
Ten years of timing observations from the nearby millisecond pulsar PSR~J0437$-$4715 leaves residuals with an rms of $199\,\text{ns}$~\citep{2008ApJ...679..675V}.

The presence of a very-long-wavelength \acf{GWB} is also not modelled by equation~\ref{eq:pulsar-toa}.
This will affect the timing residuals of pulsars differently depending on their position in the sky, giving a correlation described in~\cite{pta-hellingsdowns}.
Observations of pulsars over the sky, forming a \ac{PTA}, allow this characteristic correlation to be measured~\citep{2011ASSP...21..229H}, with a number of \acp{PTA} currently in operation~\citep{2008AIPC..983..633J, 2009arXiv0909.1058J, 2013PASA...30...17M, 2013CQGra..30v4010M}.
As a result, the residuals of pulsars have been studied extensively, and in 2023 several \acp{PTA} announced early evidence for such a correlation~\citep{pta-cpta-2023evidence,pta-nanograv-2023evidence,pta-ppta-2023evidence,pta-epta-2023evidence}.

\subsection{Geometric delay}
\label{sec:roemer}
A \ac{DCO} in the vicinity of the Solar System will pull on the observer, accelerating the \ac{SSB} relative to distant pulsars.
For a point mass $M$ at a position $\vec{x}$ relative to the \ac{SSB}, and moving with velocity $\vec{v}$, the derivative with respect to time of this acceleration is the jerk:
\begin{equation}
  \label{eq:jerk}
  \vec{j} = \frac{GM}{|\vec{x}|^{3}}\left[\vec{v} - 3(\hat{x}\cdot\vec{v})\,\hat{x}\right],
\end{equation}
where $G$ is the gravitational constant and $\hat{x}=\vec{x}/|\vec{x}|$ is the unit vector from the \ac{SSB} towards the mass.
The magnitude of the jerk is then
\begin{equation}
  |\vec{j}| = \frac{GM}{D^{3}}\sqrt{v_t^{2}+4v_r^{2}},
\end{equation}
with $D=|\vec{x}|$ the distance to the mass, $v_r=\hat{x}\cdot\vec{v}$ the radial component of $\vec{v}$ (positive for a receding object), and $v_t$ the magnitude of its transverse component.

We let $\delta \vec{r}_0$ be the displacement, $\vec{u}$ the velocity, $\vec{a}$ the acceleration, and $\vec{j}$ the jerk of the \ac{SSB} at the reference epoch $t_0$.
So, with $\tau = t - t_0$,
\begin{equation}
  \delta\vec{r}(\tau) = \delta\vec{r}_0 + \vec{u}\,\tau + \tfrac12\vec{a}\,\tau^{2} + \tfrac16\vec{j}\,\tau^{3}.
\end{equation}

We then take $\vec{j}$ to be constant over the data span $T$.
The jerk of an object at distance $D$ scales as $D^{-3}$, and $D$ changes by about $vT$ over the span for an object moving at speed $v$, so the jerk changes by a fraction of approximately $3vT/D$.
The approximation therefore requires $D/v\gg3T$.

For pulsar $i$, in the direction of the unit vector $\hat{n}_i$ from the observer, the arrival time is delayed by (or advanced by, if the \ac{SSB} displacement is towards the pulsar):
\begin{equation}\label{eq:roemer-delay}
  s^{\mathrm{G}}_i(\tau) =-\hat{n}_i\cdot\delta\vec{r}/c,
\end{equation}
where $c$ is the speed of light.
This geometric delay is the extra light-travel time caused by the displacement of the \ac{SSB} itself.

The first three terms are degenerate with the phase, spin frequency, and spin-down of the timing model, and so will be absorbed into the second-order fit to equation~\ref{eq:pulsar-toa}.
As a result only the cubic term will partially survive in the analysis, leaving the signal in the residuals as
\begin{equation}
  \label{eq:roemer-cubic}
  s^{\mathrm{G}}_i(\tau) \to -\frac{(\hat{n}_i\cdot\vec{j})}{6c}\,\tau^{3}.
\end{equation}
We will refer to this as the \ac{SSB} jerk term.

\begin{figure*}
  \centering
  \includegraphics[width=\textwidth]{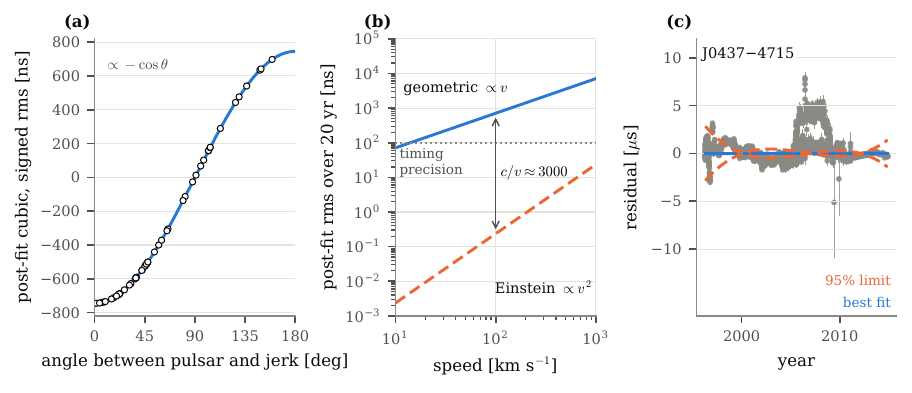}
  \caption{The \ac{SSB} jerk signal. (a)~The rms over a $20\,\mathrm{yr}$ span of the cubic signal that survives the spin fit, given the sign of its $\tau^{3}$ coefficient, for a jerk equal to the median 95\% limit directed towards the Galactic centre, against the angle between each pulsar and the jerk; the line is $\propto-\cos\theta$ and the circles are the \Npsr{} pulsars. (b)~The post-fit rms over a $20\,\mathrm{yr}$ span of the cubic delay from a $1\,M_\odot$ object on a radial approach from $0.15\,\mathrm{pc}$, for the geometric delay, whose cubic is the \ac{SSB} jerk term (pulsar along the line of approach), and the Einstein delay, against speed; the dotted line is a timing precision of $100\,\mathrm{ns}$. These values exceed those of table~\ref{tab:terms}, which are medians over random geometries. (c)~Residuals of PSR~J0437$-$4715 with the quadratic removed, before the red and DM noise are modelled, with the best-fit cubic template (posterior mean) and plus and minus the 95\% limit template for the jerk projected along this pulsar's direction ($2.5\times10^{-22}\,\mathrm{m\,s^{-3}}$). The limits in panels (a) and (c) and the distance in (b) are those of the fixed-noise search.}
  \label{fig:method}
\end{figure*}

This has the same time dependence in every pulsar, and only its amplitude, proportional to $\hat{n}_i\cdot\vec{j}$, differs.
Physically, the jerk displaces the observer by the same amount whichever pulsar is observed: a pulsar in the direction of $\vec{j}$ sees the observer move towards it, so its pulses arrive early, and a pulsar on the opposite side sees them arrive late, with an amplitude that follows the cosine of the angle between the pulsar and $\vec{j}$ (see figure~\ref{fig:method}a for an illustration of the size of this effect in the residuals).
This dipole pattern across the sky distinguishes the jerk from the other common signals in the array: a clock error is the same in every pulsar, producing a monopole signal, while a \ac{GWB} has the quadrupolar Hellings--Downs pattern.

\subsection{Einstein delay}
\label{sec:einstein-delay}

A mass near the observer also changes the rate at which the observer's clock runs relative to a distant one.
In the weak-field limit a clock near a mass runs slow, by a fraction equal to the magnitude of the Newtonian potential there divided by $c^2$, so a changing potential at the observer changes the measured \acp{TOA}.
This is distinct from the delay which a mass imposes on pulses passing close to it (section~\ref{sec:shapiro}).
The corresponding correction for the known bodies of the Solar System is a standard part of pulsar timing analysis.

First, consider a pulsar located in free space, far from any gravitating body, and an observer located a much shorter distance~$D$ from a static mass~$M$.
The observer's clock in the gravitational potential of the mass will slow, relative to the pulsar, due to the `gravitational redshift' effect:
\begin{equation}
  \label{eq:einstein-delay}
  s^{\mathrm{E}} = - \tau \frac{GM}{D c^2},
\end{equation}
which is the accumulated time difference, after a time~$\tau$ in the observer's frame, between the observer's clock and that of the distant pulsar, due to the gravitational potential, at the observer, of the mass.
This textbook effect is referred to as the `Einstein delay' in this context \citep[see e.g.,][]{edwards2006tempo2}.
As noted above, we will assume that other corrections have been applied, so that the change in equation~\ref{eq:einstein-delay} is the \emph{additional} change to the timing due to our putative \ac{DCO}.
This effect accumulates linearly with the total observation time for a static mass.
For a moving mass at an initial displacement of $\vec{x}_0$ from the \ac{SSB}, moving with velocity $\vec{v}$, the Einstein delay over a period $\tau = t - t_0$ is
\begin{equation}
  \label{eq:einstein-delay-velocity}
  s^{\mathrm{E}}(\tau) = - \frac{GM}{c^2} \int^\tau_{0} \frac{\mathrm{d}\tau'}{|\vec{x}(\tau')|},
\end{equation}
with $\vec{x}(\tau) = \vec{x}_0 + \vec{v} \tau$, and $D = |\vec{x}_0|$.
Expanding about $\tau=0$, the terms up to quadratic order will be absorbed by the fit to equation~\ref{eq:pulsar-toa}, leaving the cubic as the first term which will partially survive:
\begin{equation}\label{eq:einstein-delay-cubic}
  s^{\mathrm{E}}(\tau) \to \frac{GM}{6c^2 D^3} \left( v_t^{2}-2v_r^{2} \right) \tau^{3}.
\end{equation}
Note that the $s^{\mathrm{E}}$ term affects the observer's clock, so is the same for all pulsars, and is independent of the pulsar's location in the sky.

\subsection{Shapiro delay}
\label{sec:shapiro}

The Shapiro delay~\citep{PhysRevLett.13.789} arises when the pulses cross the curved spacetime of the moving body.
In the weak-field limit, with $r_\mathrm{o}(\tau)=|\vec{x}(\tau)|$ and $r_\mathrm{p}(\tau)=|\vec{x}(\tau)-L_i\hat{n}_i|$ the distances from the body to the observer and to a given pulsar at distance $L_i$,
\begin{equation}
  \label{eq:shapiro}
  s_i^{\mathrm{S}}(\tau) = \frac{2GM}{c^3}\ln\!\left(\frac{r_\mathrm{o}+r_\mathrm{p}+L_i}{r_\mathrm{o}+r_\mathrm{p}-L_i}\right),
\end{equation}
which varies with time only because the body moves.
This term is large only when the body is close to the \ac{LOS} to the pulsar---where $r_\mathrm{o}+r_\mathrm{p}-L_i$ is small.
For a body at the midpoint of the \ac{LOS}, moving perpendicular to it, its expansion about closest approach contains only even powers of $\tau$, and the quadratic term is absorbed by the spin-down fit, but for a general geometry odd powers appear in the expansion.
This becomes comparable to the \ac{SSB} jerk term only when the body lies very close to the \ac{LOS} to a pulsar.

For the configuration of table~\ref{tab:terms}, it reaches $10\%$ of the \ac{SSB} jerk term at an angle of about $0.75^\circ$ from the \ac{LOS}, and equals it at about $0.25^\circ$.
The chance that a body in a random direction lies within these angles of the \ac{LOS} to any of the \Npsr{} pulsars is only about $0.22\%$ and $0.025\%$ respectively.
Such an alignment would add a localised signal in one pulsar; the effect would not be observed across the array.

\subsection{The search term}
\label{sec:terms}

A moving mass will affect the arrival times of pulses in three ways.
In table~\ref{tab:terms} we calculate the size of each effect on the timing residuals from a pulsar after a second-order fit has been subtracted from the \acp{TOA} for the timing model in equation~\ref{eq:pulsar-toa}.
We show residuals over a span of $20\,\mathrm{yr}$, representative of the longest-observed pulsars in the array: the median span of a single pulsar is $12\,\mathrm{yr}$, and the longest is $29\,\mathrm{yr}$.
The largest of these, which is also shared by an entire array of pulsars, is the \ac{SSB} jerk term.
The Einstein delay is smaller than the \ac{SSB} jerk term by a factor of $v/c$, about $3\times10^{-4}$ for an object travelling at $v=100\,\mathrm{km\,s^{-1}}$, while the Shapiro delay affects only pulsars close to the \ac{LOS} to the mass.
Therefore we target the \ac{SSB} jerk term when searching for an effect created by a \ac{DCO}.

\begin{table}
  \caption{The median and central 90\% range, over $300$ random geometrical configurations, of the rms of each delay term over a $20\,\mathrm{yr}$ period after removing a quadratic, for a $1\,\Msol$ body at $0.14\,\parsec$ moving at $100\,\mathrm{km\,s^{-1}}$ and a pulsar at $1\,\mathrm{kpc}$.}\label{tab:terms}
  \centering
  \begin{tabular}{ll}
    Term      & Post-fit rms (ns)                          \\ \hline
    Geometric & {$300^{+320}_{-260}$}                      \\ % ($36$ to $620$)
    Einstein  & {$0.11^{+0.13}_{-0.10}$}                   \\
    Shapiro   & {$1.1\e{-4}$ ($1.4\e{-5}$ to $1.1\e{-3}$)} \\
  \end{tabular}
\end{table}

\section{Data}
\label{sec:data}

We use the second data release (DR2, version B) of the \ac{IPTA}~\citep{perera_ipta_2019}.

We exclude pulsars which have less than three years of data, and PSR~J2033$+$1734, leaving \Npsr{} pulsars with \Ntoa{} \acp{TOA} spanning \Tarray{} years (\ac{MJD} 46025--57052).
We omit PSR~J2033$+$1734 because 7 of its 194 pre-fit residuals differ by a whole pulse period between \texttt{PINT}~\citep{luo2021pint} and \texttt{TEMPO2}~\citep{hobbs2006tempo2}.
Our analysis, which starts from \texttt{PINT}'s pre-fit residuals and treats the timing model as linear, cannot absorb this.

We reduce the data with the DE436 planetary ephemeris~\citep{folkner_de436_2016}.
The reference epoch for the cubic fit is \ac{MJD}~53000 (though this choice does not matter once the timing model is marginalised).

\section{An array-wide search}
\label{sec:array}

Since the \ac{SSB} jerk term will appear as an effect across all pulsars in the sky, it makes sense to search for the effect in multiple sets of \acp{TOA}.
The effect depends on the angle between the \ac{LOS} to the pulsar and the \ac{DCO}, so we can also use observations from across a \ac{PTA} to constrain the components of the vector $\vec{j}$ in the case of a detection.

We first consider the case where the noise parameters of each pulsar are known, and we can fit for the \ac{SSB} jerk vector $\vec{j}$ in a linear model.
We then extend this in section~\ref{sec:joint} to the case where the noise parameters are unknown, so must be sampled jointly with the \ac{SSB} jerk vector.

\subsection{Noise model} \label{sec:noise}

We treat the timing residuals of pulsar $i$ as the sum of an \ac{SSB} jerk signal and several other contributions, each of which is Gaussian and independent of the others.
Their covariances therefore add, and the sum, $C_i$, is the covariance of the residuals of pulsar $i$ in the absence of an \ac{SSB} jerk.
We write it as
\begin{equation}
  \label{eq:covariance}
  C_i = W_i + U_i\,V_i\,U_i^{\mathrm T},
\end{equation}
where $W_i$ is diagonal and holds the noise which is independent from one \ac{TOA} to the next, and each column of $U_i$ is a function of time whose amplitude is uncertain, with the diagonal matrix $V_i$ holding the prior variances of those amplitudes.
Most of these contributions are standard in pulsar timing~\citep[e.g.][]{perera_ipta_2019,antoniadis_ipta_2022}.
Table~\ref{tab:noise} lists them, and we describe them in turn.

\begin{table*}
  \caption{The contributions to the covariance $C_i$ of the residuals of each pulsar. The last column gives the treatment in the joint analysis of section~\ref{sec:joint}; in the fixed-noise search of section~\ref{sec:fixed-noise} every sampled parameter is instead held at a fixed value.\label{tab:noise}}
  \centering
  \begin{tabular}{lllll}
    Contribution      & Origin                         & Form                                    & Parameters                             & Treatment    \\ \hline
    Measurement noise & noise in each \ac{TOA}         & independent between \acp{TOA}           & $\eta$, $\sigma_\mathrm{q}$ per system & fixed        \\
    Epoch noise       & pulse-shape variation          & shared by simultaneous \acp{TOA}        & $\sigma_\mathrm{e}$ per system         & fixed        \\
    Red noise         & rotation of the pulsar         & power law, achromatic                   & $A$, $\gamma$ per pulsar               & sampled      \\
    \ac{DM} noise     & electron column to the pulsar  & power law, $\propto\nu_\mathrm{r}^{-2}$ & $A$, $\gamma$ per pulsar               & sampled      \\
    Common process    & gravitational-wave background  & power law, same in every pulsar         & $A$, $\gamma$ for the array            & sampled      \\
    Pulsar cubic      & motion of the pulsar           & $\tau^3$                                & prior width                            & marginalised \\
    Timing model      & spin, astrometry, binary orbit & deterministic                           & flat prior                             & marginalised \\
  \end{tabular}
\end{table*}

\subsubsection{White noise}

Each \ac{TOA} is published with an uncertainty $\sigma$, estimated when the observed pulse profile is fitted to a template.
These uncertainties are imperfect, and in different ways for different observing systems, where an observing system is one combination of telescope, receiver and recording instrument.
The data we use combine many such systems, and we follow the standard practice of giving each system up to three parameters (often called EFAC, EQUAD and ECORR; see e.g.\ \citealt{agazie_nanograv_noise_2023}).

The first two correct the uncertainty of each \ac{TOA}.
A factor $\eta$ rescales $\sigma$, allowing for a system which consistently misestimates its uncertainties, and a term $\sigma_\mathrm{q}$ is added in quadrature, allowing for noise which does not diminish as the signal becomes stronger.
The diagonal elements of $W_i$ are then $(\eta\sigma)^2+\sigma_\mathrm{q}^2$.

The third allows for noise which is shared by \acp{TOA} measured at the same time, and applies only to systems which report more than one \ac{TOA} per observation.
Such systems divide each observation into several radio-frequency sub-bands and report one \ac{TOA} for each.
Individual pulses vary in shape, and an observation averages a finite number of them, so the averaged profile is displaced slightly from its long-term mean.
This displacement is the same in every sub-band of that observation, and independent from one observation to the next.
We represent it by one column of $U_i$ for each observation, equal to one for the \acp{TOA} of that observation and zero for all others, with prior variance $\sigma_\mathrm{e}^2$.
The covariance between two \acp{TOA} of the same observation is then $\sigma_\mathrm{e}^2$.

We take $\eta$, $\sigma_\mathrm{q}$ and $\sigma_\mathrm{e}$ from the published parameter file of each pulsar, and hold them fixed throughout.

\subsubsection{Red noise, dispersion-measure noise and the common process}

Three contributions vary slowly, over months to decades.
Red noise is irregularity in the rotation of the pulsar itself~\citep{shannon_assessing_2010}, and delays pulses equally at all radio frequencies.
\ac{DM} noise arises from changes in the electron density along the \ac{LOS}, which delay a pulse by an amount proportional to $\nu_\mathrm{r}^{-2}$ at radio frequency $\nu_\mathrm{r}$.
The common process has the same spectrum in every pulsar, and is included so that a \ac{GWB}~\citep{antoniadis_ipta_2022} is not mistaken for a jerk.

We represent each of these as a Fourier series~\citep{lentati_hyper_2013,vanhaasteren_gp_2014}.
The columns of $U_i$ are $\sin(2\pi f_k t)$ and $\cos(2\pi f_k t)$ for a set of frequencies $f_k$, and the coefficient of each is a zero-mean Gaussian with variance
\begin{equation}
  \Phi_k = P(f_k)\,\Delta f_k, \quad\text{with}\quad
  P(f) = \frac{A^{2}}{12\pi^{2}} \left(\frac{f}{f_\mathrm{yr}}\right)^{-\gamma} \mathrm{yr}^{3},
\end{equation}
where $\Delta f_k$ is the width of the frequency interval which $f_k$ represents and $f_\mathrm{yr}=1\,\mathrm{yr}^{-1}$.
This is the standard power-law model of pulsar timing noise, with amplitude $A$ referred to the frequency $f_\mathrm{yr}$ and spectral index $\gamma$.
Each process has its own $A$ and $\gamma$.
For \ac{DM} noise the columns are multiplied by $(\nu_\mathrm{ref}/\nu_\mathrm{r})^2$, with $\nu_\mathrm{ref}=1400\,\mathrm{MHz}$ and $\nu_\mathrm{r}$ the observing frequency of each \ac{TOA}.

A \ac{GWB} from supermassive black-hole binaries is expected to have $\gamma=13/3$~\citep{phinney_theorem_2001}, and to be correlated between pulsars.
In our baseline analysis we do not include this correlation: the common process has the same $A$ and $\gamma$ in every pulsar, but its Fourier coefficients in different pulsars are independent.
The pulsars are then independent of one another and the likelihood is a sum over them.
We examine the effect of including the correlation in section~\ref{sec:robustness}.

\subsubsection{The choice of frequencies}

The usual choice of frequencies is $f_k=k/T_\mathrm{span}$ with $\Delta f_k=1/T_\mathrm{span}$, where $T_\mathrm{span}$ is the time spanned by the \acp{TOA} of the pulsar.
This omits periods longer than the data span, and samples a steep spectrum coarsely near $1/T_\mathrm{span}$, which is where a cubic signal has most of its power.
Following the suggestion of \citet{vanhaasteren_lowrank_2015}, we therefore add lower frequencies.
We use eight intervals spaced logarithmically between $0.03/T_\mathrm{span}$ and $0.5/T_\mathrm{span}$, with $f_k$ at their geometric centres, then 12 intervals of width $0.25/T_\mathrm{span}$ between $0.5/T_\mathrm{span}$ and $3.5/T_\mathrm{span}$, and then $f_k=k/T_\mathrm{span}$ for $k\ge4$.
Red and \ac{DM} noise extend to $k=120$, a total of 137 frequencies, and the common process to $k=14$, the first 31 of the same frequencies.

We tested this set of frequencies against a direct integration over the continuous spectrum, with a quadratic removed and the red noise exceeding the white noise up to $10/T_\mathrm{span}$.
The information on a cubic term agrees to within $9\%$ for $1.5\le\gamma\le6$.
The series at $k/T_\mathrm{span}$ alone overstates it by $20\%$ at $\gamma=13/3$, and by a factor of 17 at $\gamma=6$.
Our priors extend to $\gamma=7$, and above $\gamma=6$ the agreement degrades: our frequencies overstate the information by about $35\%$ at $\gamma=6.5$.
This is because the exact information falls to zero as $\gamma\to7$, where the integral over low frequencies diverges.
The common process has no posterior support above $\gamma=6$, but the weakly constrained indices of some pulsars do.

\subsubsection{A cubic term for each pulsar}

The motion of a pulsar produces a cubic term of its own.
Its proper motion $\mu$ and radial velocity $v_r$ give an apparent \ac{LOS} jerk of magnitude $3\mu^2v_r$~\citep{liu_second_2018}, which the timing models we use do not include.
The radial velocity is mostly unknown, so we add a column $\tau^3$ to $U_i$ and give its coefficient a zero-mean Gaussian prior of width $\mu^2\sigma_v/(2c)$, with $\sigma_v=100\,\mathrm{km\,s^{-1}}$.
For PSR~J0437$-$4715 this corresponds to an apparent jerk of width $1.4\e{-22}\,\mathrm{m\,s^{-3}}$.

Two pulsars have cubic terms of other origins, and for these we take the prior variance to be infinite, so that they provide no information on the \ac{SSB} jerk.
PSR~J1024$-$0719 is in an orbit longer than 200 years which is not in its timing model, giving a second derivative of its spin frequency of $-3.92\e{-27}\,\mathrm{s^{-3}}$~\citep{bassa_millisecond_2016,kaplan_psr_2016}, equivalent to a jerk of $6.1\e{-21}\,\mathrm{m\,s^{-3}}$.
PSR~J1824$-$2452A is in the globular cluster M28~\citep{lyne_m28_1987}, whose gravitational field acts on it.

\subsubsection{The timing model}

The remaining columns of $U_i$ are those of the timing model: the derivatives of the predicted \acp{TOA} with respect to its parameters.
These are the parameters fitted in the published parameter file of each pulsar, and include the phase, frequency and spin-down of section~\ref{sec:pulsar-timing}, the position and proper motion of the pulsar, the elements of its orbit if it is in a binary, and offsets between observing systems.
We give their coefficients a flat prior, that is, an infinite variance in $V_i$.
This marginalises the timing model exactly~\citep{vanhaasteren_understanding_2013,vanhaasteren_gp_2014}, and removes from the search any signal which the timing model could absorb, including the constant, linear and quadratic parts of the delay caused by the motion of the \ac{SSB}.
It leaves an infinite constant in the determinant of $C_i$, which is the same with and without a jerk and so cancels in every comparison we make.

\subsection{Fixed noise parameters}\label{sec:fixed-noise}

For our initial fixed-noise search we set each pulsar's noise parameters before looking for an \ac{SSB} jerk signal.
White noise ($\eta$, $\sigma_\mathrm{q}$ and $\sigma_\mathrm{e}$) is taken from the pulsar's published parameter file.
The red and \ac{DM} noise parameters are held at the posterior means of a single-pulsar fit.
PSR~J1713$+$0747 also has a deterministic exponential \ac{DM} dip from an event in 2008, which IPTA DR2 models in the same way~\citep{perera_ipta_2019}; its parameters are fitted in its single-pulsar fit and held fixed afterwards.

We set convergence criteria for every parameter: an effective sample size of at least 200, and a split-chain shift of at most 0.3, where the shift is the difference between the means of the first and second halves of the chain in units of its standard deviation.
All \Npsr{} pulsars meet these.
The smallest effective sample size is 250 (PSR~J1918$-$0642), and the largest shift is 0.21 (PSR~J1600$-$3053).
This required chains longer than our usual $6\times10^4$ iterations: between $1.5\times10^5$ and $10^6$, for PSR~J1713$+$0747 and seven other pulsars.

We fix the common process parameters (using the posterior mean amplitude and spectral index of the joint analysis described in section~\ref{sec:joint}): $\log_{10}A=\gwbfixA$ and $\gamma=\gwbfixg$.
This ensures that the two searches assume the same common process.

\subsection{The likelihood}\label{sec:likelihood}

For pulsar $i$ the timing residuals are the \ac{SSB} jerk term plus noise,
\begin{equation}
  r_i = S_i\vec{j} + n_i, \quad\text{with}\quad n_i \sim \mathcal{N}(0, C_i),
\end{equation}
where $C_i$ is the covariance described in section~\ref{sec:noise}.

The matrix $S_i$ has rows $-(\tau_k^3/6c)\,\hat{n}_i^{T}$ at the \ac{TOA} times $\tau_k$, so that the delay from equation~\ref{eq:roemer-cubic} is $s^{\mathrm{G}}_i=S_i\vec{j}$.
The common process is uncorrelated between pulsars in our baseline, so the pulsars are independent and the log-likelihood is a sum over them:
\begin{equation}
  \ln L(\vec{j}) = -\tfrac12 \sum_i \left(r_i - S_i\vec{j}\right)^{T} C_i^{-1} \left(r_i - S_i\vec{j}\right) + \mathrm{const}.
\end{equation}
Expanding the square, the terms that depend on $\vec{j}$ are linear and quadratic in it:
\begin{equation}
  \ln L(\vec{j}) = \mathrm{const} + b^{T}\vec{j} - \tfrac12\,\vec{j}^{T}F\,\vec{j},
\end{equation}
with
\begin{equation}
  b = \sum_i S_i^{T}C_i^{-1}r_i, \text{ and } F = \sum_i S_i^{T}C_i^{-1}S_i.
\end{equation}
Here $F$ is the Fisher information matrix of $\vec{j}$.
It does not depend on the data because the model is linear, and $F^{-1}$ is the covariance of the maximum-likelihood jerk, $\hat{\jmath}=F^{-1}b$.
The vector $b$ carries all the dependence on the data: it is the noise-weighted correlation of the residuals with the \ac{SSB} jerk template, that is, a matched-filter output.
The data therefore enter the search only through $b$, and each pulsar contributes one 3-vector to $b$ and one $3\times3$ matrix to $F$.

Under the hypothesis that an \ac{SSB} jerk is present, $\mathcal{H}_1$, we place a prior on the jerk vector $\vec{j}$: each of its three components is an independent, zero-mean Gaussian of width $\sigma_p=10^{-21}\,\mathrm{m\,s^{-3}}$, so that $\vec{j}\sim\mathcal{N}(0,\Sigma_p)$ with $\Sigma_p=\sigma_p^2 I$, where $I$ is the $3\times3$ identity matrix.
This prior is isotropic and favours no direction on the sky.
Under the null hypothesis, $\mathcal{H}_0$, the \ac{SSB} jerk is zero.

With this prior the posterior on $\vec{j}$ is $\mathcal{N}(\Lambda^{-1}b,\,\Lambda^{-1})$, where $\Lambda=F+\Sigma_p^{-1}$.
The Bayes factor is the ratio of the evidence with a jerk to the evidence without one, and for this linear Gaussian model it has a closed form~\citep{jeffreys_theory_1998}:
\begin{align}
  \ln\mathcal{B}_{10} & = \ln \frac{\int L(\vec{j}) p(\vec{j}|\mathcal{H}_1) \, \mathrm{d}\vec{j}}{L(0)} \nonumber \\ &= \tfrac12\,b^{T}\Lambda^{-1}b - \tfrac12\ln\det\left(I+\Sigma_p F\right).
\end{align}
The first term rewards an \ac{SSB} jerk signal which fits the data.
The second is an Occam penalty, which grows with the prior width $\sigma_p$.
This means that a positive $\ln\mathcal{B}_{10}$ favours the \ac{SSB} jerk being present, and a negative value favours its absence.

\subsection{Detection threshold and sensitivity under fixed noise}\label{sec:threshold}

Noise alone can produce a positive $\ln\mathcal{B}_{10}$, so to claim a detection we need to know how large $\ln\mathcal{B}_{10}$ becomes when no \ac{SSB} jerk is present.
When the noise parameters are fixed, the residuals enter the search only through the vector $b$ (see section~\ref{sec:likelihood}), which under $\mathcal{H}_0$ is distributed as $\mathcal{N}(0,F)$.
We can therefore simulate the search on noise alone by drawing $b$ from this distribution, without generating any \acp{TOA}.
We draw $4\times10^{7}$ such realisations, compute $\ln\mathcal{B}_{10}$ for each, and set the detection threshold at the 99.9th percentile of the results.
This threshold is $\ln\mathcal{B}_{10}=\lnBcal$.
Noise alone exceeds this value in one trial in a thousand; we take a larger value as a detection.

We also quote results for a second threshold, $\mathcal{B}_{10}>\oddsthreshold$ ($\ln\mathcal{B}_{10}>\lnBodds$).
A Bayes factor above 100 is conventionally regarded as decisive evidence~\citep{jeffreys_theory_1998}, and this threshold can be applied to any analysis without simulating noise.
With fixed noise, noise alone exceeds this value with probability $\FAPodds$, compared with $10^{-3}$ for the calibrated threshold.
A Bayes factor measures the relative support which the data give the two hypotheses, not the probability that an object is present: nearby compact objects are rare a priori, and a candidate passing either threshold would need independent confirmation.
Because it includes the Occam penalty, it also depends on the width of the prior on the \ac{SSB} jerk: tripling $\sigma_p$ lowers $\ln\mathcal{B}_{10}$ by about 3.

The approach used to calibrate the threshold can also be used to determine how large an \ac{SSB} jerk must be for us to detect it.
Adding an \ac{SSB} jerk $\vec{j}$ to the residuals, $r_i \rightarrow r_i + S_i\vec{j}$, changes $b$ by $\sum_i S_i^{T}C_i^{-1}S_i\vec{j} = F\vec{j}$, so that $b\sim\mathcal{N}(F\vec{j},F)$.
We draw $2\times10^{6}$ realisations from this distribution at several amplitudes, with random isotropic directions.
We quote amplitudes relative to a reference value, $\jref=\Jlim{fixed}{med}\e{-22}\,\meter\,\second^{-3}$. %, which is the median over the sky of the 95\% upper limit found with fixed noise (section~\ref{sec:upper-limits}).
An \ac{SSB} jerk of amplitude $\jref$ exceeds the calibrated threshold in $12\%$ of trials, one of $2\jref$ in ${72\%}$, and one of $4\jref$ in $99.9\%$.

\subsection{Upper limits}\label{sec:upper-limits}

A null result still allows us to place a limit on the size of any \ac{SSB} jerk which could be present.
An object on a radial approach from the direction $\Omega$ on the sky, a unit vector pointing to the object, produces an \ac{SSB} jerk with magnitude $2GMv/D^3$ along $\Omega$ (see equation~\ref{eq:jerk}), so we limit the projection $\Omega\cdot\vec{j}$ and quote a 95\% credible upper limit on it for each direction.

A radial approach gives a positive projection and a recession a negative one, so we can restrict the limit to approaching objects by truncating the posterior for the projection to $[0,\infty)$: the upper limit, $j_\mathrm{UL}(\Omega)$, is the 95th percentile of the truncated posterior, the value for which
\begin{equation}
  P\left(0\le\Omega\cdot\vec{j}\le j_\mathrm{UL}\mid r\right) = 0.95\,P\left(\Omega\cdot\vec{j}\ge0\mid r\right).
\end{equation}

Here $r$ denotes the residuals of all the pulsars, and the definition holds for any posterior on $\vec{j}$.
For fixed noise the posterior is Gaussian, so the projection is Gaussian with mean $\mu_\Omega=\Omega^{T}\Lambda^{-1}b$ and variance $s_\Omega^2=\Omega^{T}\Lambda^{-1}\Omega$, and $j_\mathrm{UL}$ is the 95th percentile of that Gaussian truncated to $[0,\infty)$.

The component of the jerk towards an object is $-2GMv_r/D^3$ whatever its transverse motion, so the limit on $\Omega\cdot\vec{j}$ applies to any approaching object with an inward radial speed $v=-v_r$, not only to one on a purely radial approach.

We evaluate $j_\mathrm{UL}$ for $2\,000$ directions spaced quasi-uniformly in solid angle (over a Fibonacci spiral), and summarise the sky by the median of $j_\mathrm{UL}$ over the directions, which is therefore an area-weighted median.
Inverting the radial-approach \ac{SSB} jerk, a limit $j_\mathrm{UL}$ excludes an object of mass $M$ approaching with inward radial speed $v$ closer than
\begin{equation}
  \label{eq:dexcl}
  D_\mathrm{excl} = \left(\frac{2GMv}{j_\mathrm{UL}}\right)^{1/3},
\end{equation}
which scales as $j_\mathrm{UL}^{-1/3}$, so a $25\%$ tighter limit buys only about $10\%$ in distance.

\subsection{Validation with injections}
\label{sec:injection}

We tested the fixed-noise search by adding an \ac{SSB} jerk to the observed \acp{TOA} of the five pulsars that contribute most to the trace of $F$ (PSRs J1857$+$0943, J1730$-$2304, J1713$+$0747, J2124$-$3358 and J0751$+$1807), and running the detection and upper-limit stages of the pipeline on those five pulsars alone.
Unlike the approach in section~\ref{sec:threshold}, this passes the signal through the entire analysis, and shows what happens when the noise is fitted to data containing it.
These signal injections test only the fixed-noise search: they do not test the joint analysis of section~\ref{sec:joint}, which gives our main result.
We injected amplitudes from $\jref$ to $5\jref$ along Galactic longitude and latitude $(l,b)=(252^\circ,-20^\circ)$.
We then analysed each data set twice: once with the original noise parameters, which were fitted to data without the injection, and once with the red and \ac{DM} noise refitted to the injected data, using a noise model which does not include an \ac{SSB} jerk.
Each analysis has its own detection threshold, found as described in section~\ref{sec:threshold}.
We show the results in table~\ref{tab:levelC}.% and figure~\ref{fig:levelC}.

With the original noise parameters, an injection of $5\jref$ is recovered at $97\%$ of its amplitude and $9^\circ$ from its direction, with $\ln\mathcal{B}_{10}=61$.
The posterior mean agrees with the closed-form prediction to within $2\times10^{-4}$ of its standard deviation, which confirms that the pipeline responds to the injection as section~\ref{sec:likelihood} predicts.
The injection is detected at $2\jref$ and above.

With the refitted noise parameters, less of the signal is recovered, and it is not detected at any amplitude along this direction.
At $5\jref$ the recovered amplitude is $63\%$ of the injected value, the direction is $19^\circ$ away, and $\ln\mathcal{B}_{10}$ is $2.5$, below the threshold of $3.6$.
The median upper limit on these five pulsars is then $9.5\e{-22}\,\meter\,\second^{-3}$, compared with $5.7\e{-22}$ with the original noise.

The recovered amplitudes include the posterior mean of the data before any injection, which for these five pulsars with the original noise has a magnitude of $0.52\,\jref$, but a component of only $0.06\,\jref$ along the injection direction.
The change in the posterior mean caused by the injection is $95\%$ of the injected jerk at every amplitude with the original noise, and between $57$ and $62\%$ with the noise refitted, measured from the same starting point.

The direction of the \ac{SSB} jerk also matters.
For an injection of $5\jref$ towards PSR~J1713$+$0747, refitting lowers the recovered amplitude from $92\%$ to $72\%$ of the injected value and $\ln\mathcal{B}_{10}$ from $65$ to $4.7$, which remains just above its threshold of $3.6$.

The refitted noise does not simply absorb the signal by becoming louder at all frequencies.
Along $(252^\circ,-20^\circ)$ the spectra of the pulsars which change most become steeper while their amplitude at $1\,\mathrm{yr}^{-1}$ falls: at $5\jref$ the red-noise index of PSR~J1857$+$0943 rises from $2.9$ to $6.0$, and that of PSR~J1713$+$0747 from $3.4$ to $5.8$.
This adds noise power at periods much longer than a year, where the cubic delay produced by the \ac{SSB} jerk has most of its power, so the noise model can account for part of the signal.
The fixed-noise results are therefore conditional on noise parameters fitted without an \ac{SSB} jerk, and the sensitivity to a real signal is weaker than they suggest.

We also test the coverage of the fixed-noise upper limits for the full array, drawing $b$ as in section~\ref{sec:threshold} with jerks in random directions.
In directions where the true projection of the jerk is positive, the 95\% limit exceeds it in $99.3\%$, $97.6\%$, $95.4\%$ and $92.8\%$ of cases for jerk amplitudes of $1$, $2$, $4$ and $10\,\jref$ respectively.
The coverage falls below the nominal value only for jerks well beyond the width of the prior, which draws the posterior towards zero.

\begin{table}
  \centering
  \caption{Injections of an \ac{SSB} jerk $\vec{j}$ along $(l,b)=(252^\circ,-20^\circ)$ into the \acp{TOA} of the five most informative pulsars.
    The recovered amplitude is a percentage of the injected value.
    Each threshold is the value of $\ln\mathcal{B}_{10}$ that noise alone exceeds once in a thousand trials for that analysis.
    \label{tab:levelC}}
  \setlength{\tabcolsep}{3pt}
  \begin{tabular}{ccccccc}
    \hline
                      & \multicolumn{3}{c}{Original noise} & \multicolumn{3}{c}{Refitted noise}                                                      \\
    $|\vec{j}|/\jref$ & Recov.                             & $\ln\mathcal{B}_{10}$              & Thresh. & Recov. & $\ln\mathcal{B}_{10}$ & Thresh. \\
    \hline
    1                 & 116\%                              & $0.3$                              & 2.9     & 100\%  & $-2.1$                & 3.3     \\
    2                 & 103\%                              & $9.0$                              & 2.9     & 79\%   & $-0.6$                & 3.4     \\
    3                 & 99\%                               & $22$                               & 2.9     & 71\%   & $0.4$                 & 3.5     \\
    4                 & 98\%                               & $39$                               & 2.9     & 67\%   & $1.1$                 & 3.6     \\
    5                 & 97\%                               & $61$                               & 2.9     & 63\%   & $2.5$                 & 3.6     \\
    \hline
  \end{tabular}
\end{table}

\section{Joint noise and signal sampling}
\label{sec:joint}

The closed form we have discussed so far assumes fixed noise, and so ignores the uncertainty in each pulsar's noise parameters $\psi$.
This can overstate the sensitivity of the array, as demonstrated in section~\ref{sec:injection}: when the noise is fitted to data that contain a signal, part of the signal is absorbed into the noise model.
We therefore sample the noise parameters together with the \ac{SSB} jerk.

The noise parameters $\psi$ are, for each pulsar, the amplitude $\log_{10}A$ and spectral index $\gamma$ of its red noise and of its \ac{DM} noise, and, for the whole array, the amplitude and spectral index of the common process:
\begin{itemize}
  \item red noise and \ac{DM} noise: $\log_{10}A$ uniform in $[-20,-11]$ and $\gamma$ uniform in $[0,7]$, for each pulsar;
  \item common process: $\log_{10}A$ uniform in $[-18,-11]$ and $\gamma$ uniform in $[0,7]$.
\end{itemize}
This is four parameters per pulsar and two for the common process, $210$ in total for \Npsr{} pulsars.
The white-noise parameters ($\eta$, $\sigma_\mathrm{q}$ and $\sigma_\mathrm{e}$) stay fixed at their single-pulsar values.

For a given $\psi$ the \ac{SSB} jerk signal is linear and Gaussian, so we can marginalise it analytically rather than sampling it.
Let $L_0(\psi)$ be the likelihood of the residuals with no \ac{SSB} jerk, and $R(\psi)=\mathcal{B}_{10}$ the closed-form Bayes factor of section~\ref{sec:likelihood} evaluated with the covariances $C_i$ set by $\psi$.
The marginal likelihood with an \ac{SSB} jerk signal is $L_0(\psi)R(\psi)$, so the distribution we sample is
\begin{equation}
  p(\psi\mid r) \;\propto\; L_0(\psi)\,R(\psi)\, p(\psi),
\end{equation}
where $p(\psi)$ is the prior above.

For a given $\psi$, the \ac{SSB} jerk posterior is the Gaussian $\mathcal{N}(\Lambda^{-1}b,\,\Lambda^{-1})$ of section~\ref{sec:likelihood}, with $b$, $F$ and $\Lambda$ evaluated at that $\psi$.
The \ac{SSB} jerk posterior is the equal-weight mixture of these Gaussians over the chain, and we take its upper limit in each direction as defined in section~\ref{sec:upper-limits}, truncating the mixture as a whole to non-negative projection.

The Bayes factor follows from the same samples.
The samples are drawn with the jerk included, so averaging $R^{-1}$ over them gives
\begin{equation}
  \langle R^{-1}\rangle
  % = \frac{\int L_0\,\pi\,\mathrm{d}\theta}{\int L_0\,R\,\pi\,\mathrm{d}\theta}
  = \frac{\int L_0\,p(\psi)\,\mathrm{d}\psi}{\int L_0\,R\,p(\psi)\,\mathrm{d}\psi}
  = \frac{Z_0}{Z_1},
\end{equation}
the ratio of the evidences without and with a jerk, and hence $\ln\mathcal{B}_{10}=-\ln\langle R^{-1}\rangle$.

\subsection{Sampling}

We sample $\psi$ with Metropolis updates applied to one block of parameters at a time~\citep{tierney_markov_1994}.
In each sweep we visit in turn the block of four parameters belonging to each pulsar (its red and \ac{DM} amplitudes and indices) and the block holding the common-process amplitude and index.
For each block we propose new values for the parameters in that block only, holding all the others fixed, and accept or reject the proposal using the full target distribution above.
This keeps every proposal low-dimensional, and a change to one pulsar's block alters only that pulsar's contribution to the likelihood.
The proposals are Gaussian random walks whose covariance is adapted from the chain's own history~\citep{haario_adaptive_2001}, and the adaptation is frozen after burn-in so that the post-burn-in chain is a valid Markov chain.
To improve mixing we also add independence proposals (two per block per sweep) for the red and \ac{DM} noise, each of which redraws one amplitude and index pair, or only its amplitude, from the prior.
These let the chain move between a pulsar having red noise and having none, which a random walk crosses only slowly.

Each update would otherwise be expensive, but two features make it manageable.
We marginalise the timing-model, epoch, and cubic columns of each pulsar, which leaves 548 Fourier columns per pulsar (the common process shares frequencies with the red noise), so a noise update costs one Cholesky factorisation of that size.
The slowest of these columns are almost indistinguishable from the timing model, and from one another once it is removed, so forming their inner products directly loses numerical precision.
We therefore marginalise by an orthogonal (QR) decomposition of the noise-weighted design matrix, and scale the system which remains by the prior standard deviations of its coefficients before factorising it, which keeps it well conditioned, however loud the noise.
Because the common process is uncorrelated between pulsars the likelihood is a sum over pulsars, so an update to one pulsar reuses the cached terms of the others.

We ran eight chains of $40\,000$ sweeps from dispersed starting points, discarded $10\,000$ sweeps as burn-in, and thinned by ten, leaving $24\,000$ samples.
The chains are well converged.
We test this with the split $\hat R$ statistic, which compares the variance between half-chains with the variance within them, and tends to 1 as the chains converge.
The largest split $\hat R$ of any noise parameter is $1.008$ (PSR~J1843$-$1113) and the smallest effective sample size is $1\,300$ (PSR~J1802$-$2124).
For the mean \ac{SSB} jerk and $\ln R$, $\hat R<1.001$ while the effective sample sizes are above $10\,000$, and the eight chains give $\ln\mathcal{B}_{10}$ within $\pm0.02$ of one another.

As a check on the Bayes factor we also sampled the noise without an \ac{SSB} jerk signal, in eight chains of $20\,000$ sweeps.
The same ratio of evidences is the average of $R$ over those samples, $\mathcal{B}_{10}=\langle R\rangle_0$, which gives $\ln\mathcal{B}_{10}=-5.78\pm0.01$, in agreement with $-5.781\pm0.004$ from the chains with the \ac{SSB} jerk signal.

\subsection{The Bayes factor when a signal is present}
\label{sec:factorised}

With an \ac{SSB} jerk signal in the data the noise posterior can have two well-separated states.
In one the noise is as it is without the signal, and the \ac{SSB} jerk accounts for the signal.
In the other there is no jerk, and the common process is much steeper and takes its place: this is uncorrelated between pulsars, and with nearly all its power at periods longer than the data it gives every pulsar a cubic of its own, which can be chosen to match a dipole.
Chains sampled with the jerk then rarely or never visit the second state, and chains sampled without it the first, so neither average of the previous section can be relied upon.
For example, we added a jerk of $1.3\e{-21}\,\meter\,\second^{-3}$ towards $(l,b)=(252^\circ,-20^\circ)$ to the data.
The common process then moves from $\log_{10}A=-14.3$, $\gamma=4.0$ in the chains with a jerk to $\log_{10}A=-15.4$, $\gamma=6.5$ in those without one, and the two averages give $\ln\mathcal{B}_{10}=13.8\pm1.1$ and $-2.0\pm0.1$, although both sets of chains meet our convergence criteria.

We therefore evaluate the evidences in a second way, which uses no Markov chain.
For a given common process $c=(\log_{10}A,\gamma)$ and jerk $\vec{j}$ the pulsars are independent, and pulsar $i$ depends on the jerk only through $s=\hat{n}_i\cdot\vec{j}$.
Writing $\psi_i$ for its own four noise parameters, we compute
\begin{equation}
  I_i(c,s)=\int p(\psi_i)\,L_i(\psi_i,c,s)\,\mathrm{d}\psi_i ,
\end{equation}
where $L_i$ is its likelihood, and then the evidences with and without a jerk are
\begin{align}
  Z_1 & =\int p(c)\,p(\vec{j})\prod_i I_i(c,\hat{n}_i\cdot\vec{j})\,\mathrm{d}c\,\mathrm{d}\vec{j}, \\
  Z_0 & =\int p(c)\prod_i I_i(c,0)\,\mathrm{d}c ,
\end{align}
integrals over only five and two dimensions.
We evaluate each $I_i$ on a grid of $c$ and $s$ by importance sampling in $\psi_i$, with $4\,000$ draws from a distribution fitted to samples from our chains, mixed with the prior so that states which no chain visited are still covered.
Since $L_i$ is Gaussian in $s$ for fixed noise, the dependence on $s$ costs nothing.
We integrate over $c$ on the grid, and over $\vec{j}$ by adaptive importance sampling.
A jerk $\vec{j}_*$ added to the data only replaces $I_i(c,s)$ by $I_i(c,s-\hat{n}_i\cdot\vec{j}_*)$, so the same tables serve every injection.

On the observed data this gives $\ln\mathcal{B}_{10}=-5.78$, as the chains do, and without PSRs J1857$+$0943 or J1939$+$2134 it gives $-5.23$ and $-5.63$, against $-5.25$ and $-5.62$ from the chains.
With the injected jerk above it gives $\ln\mathcal{B}_{10}=5.8\pm0.1$, where the uncertainty is estimated by using two independent halves of the draws; it lies between the two chain averages, and its jerk posterior agrees with that of the chains sampled with the jerk.

\section{Results}
\label{sec:results}

We apply the search to the \acp{TOA} from \Npsr{} pulsars, as described in section~\ref{sec:data}.
We sample the amplitude and spectral index of the common process together with the jerk and the noise, and find $\log_{10}A=-14.29\pm0.18$ and $\gamma=4.0\pm0.4$.
Each pulsar constrains only the component of the jerk along its own direction, with an inverse variance given by the trace of $F_i=S_i^{T}C_i^{-1}S_i$, so we measure its share of the information as $\mathrm{tr}\,F_i/\mathrm{tr}\,F$, evaluated with fixed noise.

This information is concentrated in a few pulsars: PSR~J1857$+$0943 carries about $26\%$ of the total, PSRs J1730$-$2304 and J1713$+$0747 about $8\%$ each, and the five most informative pulsars (these three, J2124$-$3358 and J0751$+$1807) about $55\%$.

\begin{table*}
  \caption{The result of the array-wide jerk search on \Npsr{} IPTA DR2 pulsars.
    In the joint search the noise parameters and the common-process amplitude and spectral index are sampled with the jerk (the main result); in the fixed-noise search the noise is held at the single-pulsar posterior means and the common process at the joint analysis's posterior mean.}
  \label{tab:result}
  \centering
  \begin{tabular}{lll}
    Quantity                                    & Joint noise and signal                             & Fixed noise                                        \\ \hline
    $\ln\mathcal{B}_{10}$ (signal vs no signal) & $-5.8$                                             & $\lnBfixed$                                        \\
    95\% limit, median over sky                 & $\Jlim{joint}{med}\e{-22}\,\meter\,\second^{-3}$   & $\Jlim{fixed}{med}\e{-22}\,\meter\,\second^{-3}$   \\
    95\% limit, best direction                  & $\Jlim{joint}{best}\e{-22}\,\meter\,\second^{-3}$  & $\Jlim{fixed}{best}\e{-22}\,\meter\,\second^{-3}$  \\
    95\% limit, worst direction                 & $\Jlim{joint}{worst}\e{-22}\,\meter\,\second^{-3}$ & $\Jlim{fixed}{worst}\e{-22}\,\meter\,\second^{-3}$ \\
  \end{tabular}
\end{table*}

\begin{figure}
  \centering
  \includegraphics[width=\columnwidth]{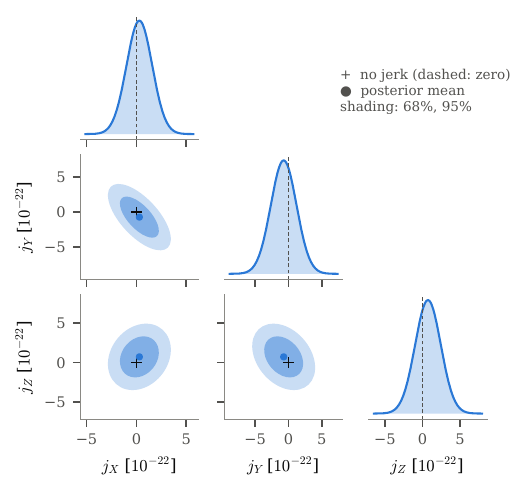}
  \caption{Posterior on the \ac{SSB} jerk signal in Galactic Cartesian components, $j_X$ towards the Galactic centre, $j_Y$ towards $l=90^\circ$ and $j_Z$ towards the north Galactic pole, in units of $10^{-22}\,\mathrm{m\,s^{-3}}$. The diagonal panels show the marginal posteriors and the others the joint 68\% and 95\% regions. The cross and dashed lines mark zero jerk. The prior has a width of $10^{-21}\,\mathrm{m\,s^{-3}}$ per component, comparable to the extent of the panels. The posterior is that of the joint noise and signal analysis, shown as a Gaussian with the mean and covariance of the posterior mixture.}
  \label{fig:posterior}
\end{figure}

We find no evidence for an \ac{SSB} jerk signal, as shown in table~\ref{tab:result}.
The joint analysis gives $\ln\mathcal{B}_{10}=-5.8$, and zero jerk lies well inside the 68\% credible region of the posterior (figure~\ref{fig:posterior}).
The negative $\ln\mathcal{B}_{10}$ comes from the Occam penalty, since the part of $\ln\mathcal{B}_{10}$ which depends on the data cannot be negative; the penalty is large because the prior is much wider than the limit.
Holding the noise fixed leads to the same conclusion, with $\ln\mathcal{B}_{10}=\lnBfixed$, well below the calibrated threshold of $\lnBcal$.
It does, however, overstate the sensitivity: sampling the noise weakens the median upper limit by $\Jlimpenalty\%$, from $\jref=\Jlim{fixed}{med}\e{-22}$ to $\Jlim{joint}{med}\e{-22}\,\meter\,\second^{-3}$.

\begin{figure*}
  \centering
  \includegraphics[width=0.85\textwidth]{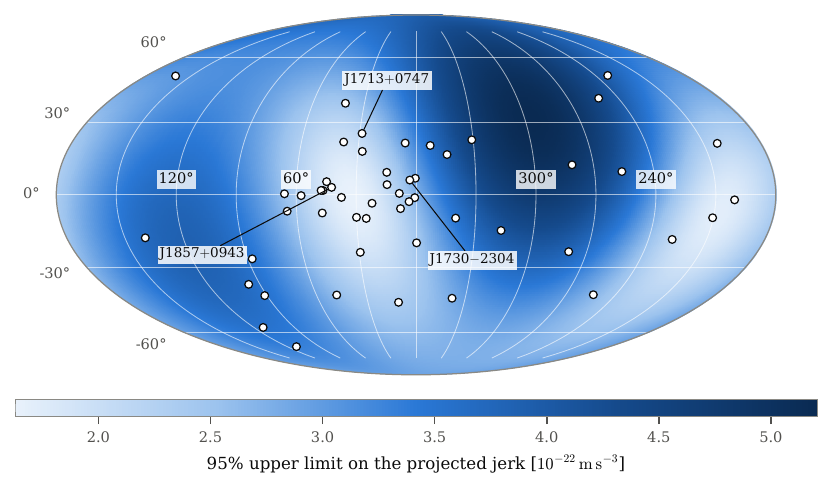}
  \caption{The 95\% upper limit from the joint analysis on the projected jerk as a function of direction, in Galactic coordinates with the Galactic centre at the centre of the map and longitude increasing to the left. Circles mark the \Npsr{} pulsars, and the three most informative are labelled.}
  \label{fig:skymap}
\end{figure*}

The limit varies by a factor of $\Jlimskyratio$ across the sky (see figure~\ref{fig:skymap}), from $\Jlim{joint}{best}\e{-22}\,\meter\,\second^{-3}$ towards $l\approx{210^\circ}$, $b\approx{-8^\circ}$ to $\Jlim{joint}{worst}\e{-22}\,\meter\,\second^{-3}$ towards $l\approx{297^\circ}$, $b\approx{28^\circ}$.
It is weakest close to the axis along which the posterior is widest, where the array's pulsars provide the least information.

The posterior on the projected jerk has the same width towards a direction and towards its opposite, so differences between those two limits come from the posterior mean, which for this null result reflects the particular noise realisation.
We show the corner plot of the posterior over the \ac{SSB} jerk vector components in figure~\ref{fig:posterior}.

\begin{figure}
  \centering
  \includegraphics[width=\columnwidth]{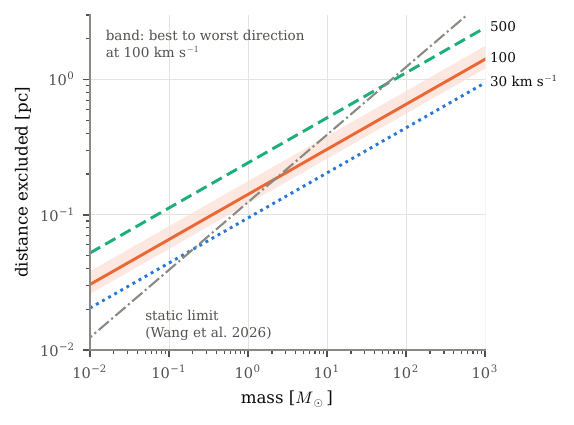}
  \caption{The distance within which a \ac{DCO} on a radial approach is excluded at 95\% credibility, against its mass, for three speeds and the median-over-sky limit of the joint noise and signal analysis. The shaded band spans the best and worst directions at $100\,\mathrm{km\,s^{-1}}$. In grey we also show the quasi-static limit of \citet{wang_binary_2026}, for half of the sky, which is independent of the speed.}
  \label{fig:exclusion}
\end{figure}

Table~\ref{tab:exclusion} gives the exclusion distance of a \ac{DCO} according to equation~\ref{eq:dexcl} for the median limit, and figure~\ref{fig:exclusion} shows it as a function of mass for \acp{DCO} at three different speeds.
We quote $100\,\kilo\meter\,\second^{-1}$ as a representative speed, but remnants may move faster or slower.
Young isolated pulsars have three-dimensional velocities whose distribution peaks at about $150$--$200\,\kilo\meter\,\second^{-1}$~\citep{disberg_kick_2025}, which is somewhat lower than earlier estimates~\citep[e.g.][]{hobbs_statistical_2005}, while microlensing suggests that \ac{BH} natal kicks may typically be $100\,\kilo\meter\,\second^{-1}$ or less~\citep{koshimoto_influence_2024}.
For a given mass the exclusion distance scales as $v^{1/3}$, and the corresponding arrival time as $v^{-2/3}$.

\begin{table}
  \caption{Distance within which a \ac{DCO} on a radial approach is excluded at 95\% credibility, from the median-over-sky 95\% limit of the joint noise and signal analysis. This is a limit on a null result, not the distance at which a \ac{DCO} would be detected (section~\ref{sec:threshold}). Entries marked $\dagger$ are approximate, because the jerk of an object at that distance changes by more than $10\%$ over the {$\Tarray\,\mathrm{yr}$} span (section~\ref{sec:roemer}).\label{tab:exclusion}}
  \centering
  \begin{tabular}{llll}
    Mass         & $30\,\kilo\meter\,\second^{-1}$ & $100\,\kilo\meter\,\second^{-1}$      & $500\,\kilo\meter\,\second^{-1}$      \\ \hline
    $0.1\,\Msol$ & $\Dexcl{0.1}{30}\,\parsec$      & $\Dexcl{0.1}{100}\,\parsec^{\dagger}$ & $\Dexcl{0.1}{500}\,\parsec^{\dagger}$ \\
    $1\,\Msol$   & $\Dexcl{1}{30}\,\parsec$        & $\Dexcl{1}{100}\,\parsec$             & $\Dexcl{1}{500}\,\parsec^{\dagger}$   \\
    $10\,\Msol$  & $\Dexcl{10}{30}\,\parsec$       & $\Dexcl{10}{100}\,\parsec$            & $\Dexcl{10}{500}\,\parsec$            \\
    $100\,\Msol$ & $\Dexcl{100}{30}\,\parsec$      & $\Dexcl{100}{100}\,\parsec$           & $\Dexcl{100}{500}\,\parsec$           \\
  \end{tabular}
\end{table}

These limits complement the quasi-static limit of \citet{wang_binary_2026} from binary pulsars, which excludes a $1\,\Msol$ source within $0.12\,\parsec$, and a $10\,\Msol$ source within $0.39\,\parsec$, over half the sky.
For a $1\,\Msol$ object our median-sky reach is $\Dexcl{1}{30}$, $\Dexcl{1}{100}$ and $\Dexcl{1}{500}\,\parsec$ at $30$, $100$ and $500\,\mathrm{km\,s^{-1}}$.
Their reach scales as $M^{1/2}$, because they measure the acceleration $GM/D^2$, whereas ours scales as $M^{1/3}$ at fixed speed, because the jerk is proportional to $GMv/D^3$.
The jerk therefore reaches further below a mass which depends on the speed, about $\Mcrossslow$, $\Mcrossmid$ and $\Mcrossfast\,\Msol$ at $30$, $100$ and $500\,\mathrm{km\,s^{-1}}$, and the acceleration reaches further above it (see figure~\ref{fig:exclusion}).
Unlike the acceleration, the jerk also depends on the motion of the object, and so carries information about whether it is approaching or receding.%

Planetary ephemerides also constrain a distant mass, through its tidal field, which scales as $M/D^{3}$.
\citet{wang_binary_2026} normalise the constraint of \citet{fienga_new_2020} to $5\,M_\oplus$ at $500$~au and scale it in this way.
For $1\,\Msol$ the same scaling gives about $0.1\,\parsec$, comparable to our reach, and with the same dependence on the cube root of the mass.

\subsection{Notice of an approaching object}
\label{sec:notice}

An object at distance $D$ approaching with inward radial speed $v$ has a jerk component towards it of $2GMv/D^3$ (equation~\ref{eq:jerk}).
An object which the limit excludes within $D_\mathrm{excl}$ (equation~\ref{eq:dexcl}) would therefore, at 95\% credibility, take at least $D_\mathrm{excl}/v$ to reach the Solar System approaching at that speed.
Table~\ref{tab:notice} gives this time: it is about $\Tarr{1}{100}$ years for a $1\,\Msol$ \ac{DCO} at $100\,\kilo\meter\,\second^{-1}$, and about $\Tarr{10}{100}$ years for a $10\,\Msol$ one.
A faster object of the same mass could arrive sooner, so an entry is not a bound for all higher speeds.
For purely transverse motion the jerk is smaller by a factor of two at fixed $D$, and points along $\vec{v}$ rather than towards the object (equation~\ref{eq:jerk}). The limit which applies is then that in the direction of motion, and for the median limit the exclusion distance is smaller by $2^{-1/3}\approx0.79$. Such an object is not approaching, so no arrival time follows.

The limit describes objects present while the data were taken, which end by early 2015 (\ac{MJD} 57052).
The sensitivity of the data also determines how much warning there would be of one arriving later, since an approaching object must cross the distance at which it becomes detectable.
We define the detection horizon as the distance within which an object on a radial approach would be detected from $\Pdet\%$ of directions, given the observed noise.
To measure this we add an \ac{SSB} jerk signal for such an object to the timing residuals, towards each of $200$ directions spread quasi-uniformly over the sky and at a series of amplitudes, and evaluate $\ln\mathcal{B}_{10}$ for the joint analysis as in section~\ref{sec:factorised}.

We assume a detection is made in a data set of equal sensitivity, with the signal of an arriving object building up over the observing span.
For a $1\,\Msol$ object at $100\,\mathrm{km\,s^{-1}}$ the horizon is $\Dhor{odds}\,\mathrm{pc}$ for $\mathcal{B}_{10}>\oddsthreshold$, giving $\Thor{odds}$ years of warning, and $\Dhor{cal}\,\mathrm{pc}$ ($\Thor{cal}$ years) for $\ln\mathcal{B}_{10}>\lnBcal$.
The horizon depends only weakly on the threshold: it scales as the inverse cube root of the \ac{SSB} jerk needed for detection, so a fractional change in that jerk changes the distance by only a third as much.
For other objects the warning time scales approximately as $M^{1/3}v^{-2/3}$.
A detection would measure the \ac{SSB} jerk, but this alone would not give the time to arrival.
Half of all directions are detected for $\mathcal{B}_{10}>\oddsthreshold$ once the object is within $0.109\,\mathrm{pc}$, and all of them within about $0.09\,\mathrm{pc}$.
PSR~J1939$+$2134, whose noise our model appears to describe poorly (which we discuss in section~\ref{sec:robustness}), can matter greatly in a single direction: for the injection of section~\ref{sec:factorised}, leaving it out raises $\ln\mathcal{B}_{10}$ from $5.8$ to $16.4$.
Over the whole sky it matters little: without it the horizons are $0.099$ and $0.106\,\mathrm{pc}$ for the two thresholds, within $2\%$ of the values with it.

The component of the \ac{SSB} jerk along the direction to the object, $-2GMv_r/D^3$ for radial velocity $v_r$, changes sign with $v_r$, so given the direction to the object (that of the acceleration) the jerk distinguishes an approaching object from a receding one.
A measurement of the \ac{SSB} jerk could be combined with one of the acceleration of the \ac{SSB} to estimate the time to arrival.
Binary pulsars constrain this acceleration, because it contributes to the apparent rate of change of their orbital periods, which can otherwise be predicted~\citep{shklovskii_1970,damour_orbital_1991,zakamska_constraints_2005,wang_binary_2026}.
For an object on a radial approach, the ratio of its acceleration $GM/D^2$ to its jerk is $D/(2v)$, half the time to arrival.
Using this requires the object's acceleration to be separated from other contributions, notably that of the Galaxy, which is much larger.

\begin{table}
  \caption{The time, $D_\mathrm{excl}/v$, which a \ac{DCO} excluded within $D_\mathrm{excl}$, approaching at a speed $v$, would take to reach the Solar System, for the median-over-sky 95\% limit of the joint analysis, in years.\label{tab:notice}}
  \centering
  \begin{tabular}{llll}
    Mass         & $30\,\kilo\meter\,\second^{-1}$ & $100\,\kilo\meter\,\second^{-1}$ & $500\,\kilo\meter\,\second^{-1}$ \\ \hline
    $0.1\,\Msol$ & $\Tarr{0.1}{30}$                & $\Tarr{0.1}{100}$                & $\Tarr{0.1}{500}$                \\
    $1\,\Msol$   & $\Tarr{1}{30}$                  & $\Tarr{1}{100}$                  & $\Tarr{1}{500}$                  \\
    $10\,\Msol$  & $\Tarr{10}{30}$                 & $\Tarr{10}{100}$                 & $\Tarr{10}{500}$                 \\
    $100\,\Msol$ & $\Tarr{100}{30}$                & $\Tarr{100}{100}$                & $\Tarr{100}{500}$                \\
  \end{tabular}
\end{table}

\subsection{Robustness}
\label{sec:robustness}

\begin{table}
  \caption{Dependence of the result on the pulsars included and on the fixed inputs. The first four rows are joint analyses and the remainder use the fixed-noise search. Limits are in $\meter\,\second^{-3}$.\label{tab:sensitivity}}
  \centering
  \setlength{\tabcolsep}{3pt}
  \begin{tabular}{lcc}
    Variant                             & $\ln\mathcal{B}_{10}$ & Median 95\% limit          \\ \hline
    Joint analysis                      & ${-5.8}$              & $\Jlim{joint}{med}\e{-22}$ \\
    {Joint, without J1939$+$2134}       & ${-5.6}$              & ${3.0\e{-22}}$             \\
    {Joint, without J1857$+$0943}       & ${-5.3}$              & ${3.5\e{-22}}$             \\
    {Joint, with a clock-like monopole} & ${-5.2}$              & ${3.1\e{-22}}$             \\
    Fixed-noise baseline                & ${-6.06}$             & ${2.79}\e{-22}$            \\
    Ephemeris DE421 (baseline DE436)    & ${-6.01}$             & ${2.78\e{-22}}$            \\
    Ephemeris DE440                     & ${-6.01}$             & ${2.78\e{-22}}$            \\
    Uncorrelated, array-span grid       & ${-6.06}$             & ${2.79\e{-22}}$            \\
    Hellings--Downs, array-span grid    & ${-6.01}$             & ${2.64\e{-22}}$            \\
  \end{tabular}
\end{table}

To assess how robust the result is to our assumptions and choices, we repeated the analysis with a number of changes, made one at a time.

PSR~J1939$+$2134 holds only about $0.2\%$ of the information on the jerk, but its own residuals prefer a jerk component along its \ac{LOS} of $(5.4\pm1.5)\e{-21}\,\meter\,\second^{-3}$, $3.6$ standard deviations from zero (the median over the noise samples of the joint analysis, with a flat prior on that component).
This is about ten times greater than the largest of our upper limits, so a jerk of the \ac{SSB} cannot be its cause; it is more likely to be particular to the pulsar, for instance noise which our model does not describe.
Leaving the pulsar out changes $\ln\mathcal{B}_{10}$ from $-5.8$ to $-5.6$, and the median limit from $\Jlim{joint}{med}$ to $3.0\e{-22}\,\meter\,\second^{-3}$.

Allowing also for a cubic term common to every pulsar, as an error in the reference clock would give, with the same prior as one component of the jerk, changes $\ln\mathcal{B}_{10}$ to $-5.2$ and the median limit to $3.1\e{-22}\,\meter\,\second^{-3}$.
The monopole itself is $(-1.3\pm0.9)\e{-22}\,\meter\,\second^{-3}$, consistent with zero.
PSR~J1857$+$0943 holds about a quarter of the information, more than any other pulsar, and part of it comes from its early Arecibo data.
Without it $\ln\mathcal{B}_{10}$ is $-5.3$, and the median limit is $3.5\e{-22}\,\meter\,\second^{-3}$, $11\%$ weaker, which for a $1\,\Msol$ object at $100\,\mathrm{km\,s^{-1}}$ reduces the exclusion distance from $0.142$ to $0.137\,\parsec$.

No variation of analysis inputs that we tested produces a detection.
We tested the remaining inputs using the fixed-noise search, changing one of them at a time (table~\ref{tab:sensitivity}).
Replacing the DE436 ephemeris with DE421 or DE440 changes the median limit by at most $0.3\%$, the limit in the best direction by up to $6\%$, and the posterior mean by less than $0.2$ standard deviations in each component, although this does not account for the uncertainty in the planetary masses and orbits~\citep{park_de440_2021,vallisneri_modeling_2020}.

The baseline analysis takes the common process to be independent between pulsars.
For an isotropic \ac{GWB} the Fourier coefficients $a_{ik}$ and $a_{jk}$ of pulsars $i$ and $j$ at frequency $f_k$ are instead correlated,
\begin{equation}
  \langle a_{ik}a_{jk}\rangle=\Gamma_{ij}\,\Phi_k,
\end{equation}
where $\Gamma_{ij}$ is the Hellings--Downs function~\citep{pta-hellingsdowns},
\begin{equation}
  \label{eq:hd}
  \Gamma_{ij} = \tfrac32\,\xi_{ij}\ln \xi_{ij} - \tfrac14\,\xi_{ij} + \tfrac12,
\end{equation}
with $\xi_{ij}=\tfrac12\left(1-\cos\theta_{ij}\right)$ and $\theta_{ij}$ the angle between the two pulsars, for $i\neq j$, and $\Gamma_{ii}=1$, which is larger than the limit of $\tfrac12$ as $\theta_{ij}\to0$ because the residuals of a single pulsar also contain the uncorrelated pulsar term.
This requires every pulsar to use the same frequencies, and the likelihood is then no longer a sum over pulsars.
Putting the common process on a single frequency grid spanning the whole array leaves the result essentially unchanged.
Including the Hellings--Downs correlation of equation~\ref{eq:hd} on that grid then tightens the median limit by $5\%$, and weakens it in the worst direction by $7\%$.

The Bayes factor depends strongly on the prior on the \ac{SSB} jerk, with $\ln\mathcal{B}_{10}$ falling from ${-0.8}$ to ${-9.3}$ as the width of the Gaussian prior increases from $10^{-22}$ to $3\times10^{-21}\,\meter\,\second^{-3}$.
Widening the prior beyond our choice changes the 95\% quantile of $|\vec{j}|$ by less than ${2\%}$, but priors that favour small jerks give tighter limits.
We also tried priors on the distance of a nearby $1\,\Msol$ body.
These use the fixed-noise search, a speed of $100\,\mathrm{km\,s^{-1}}$, and isotropically distributed directions of both position and velocity.
The data raise the 95\% lower bound on its distance substantially only if the prior gives appreciable weight to small distances: from $0.013$ to ${0.17}\,\parsec$ for a prior uniform in $\log D$ between $0.01$ and $1\,\parsec$, but only from $0.37$ to $0.38\,\parsec$ for one uniform in volume within $1\,\parsec$.
For a prior uniform in volume within $10\,\parsec$, about the expected distance of the nearest compact remnant, the bound stays at $3.7\,\parsec$: under such a prior the data add nothing measurable.

\section{Limitations}
\label{sec:limitations}

The search treats the signal as being produced by a constant \ac{SSB} jerk, and the noise as including a spatially uncorrelated common process.
The white noise is also fixed.
We have assumed that the \ac{SSB} jerk is constant, but in the case of $1\,\Msol$ at $100\,\kilo\meter\,\second^{-1}$ it changes by about $7\%$ over the full \Tarray{} years; closer or faster objects would need the time derivative of the \ac{SSB} jerk in the model.

The effects we do not include are:
(i) errors in the Solar System ephemeris, which also give dipolar residuals with periods (Jupiter's about $12\,\mathrm{yr}$, Saturn's about $29\,\mathrm{yr}$) which are comparable to the data span (swapping between published ephemerides changes the median limit by at most $0.3\%$, but we do not marginalise over the planetary masses and orbits);
(ii) the Hellings--Downs correlation of the background, which tightens the median limit by $5\%$ in a fixed-noise analysis but is not included in the joint analysis;
(iii) uncertainty in the white noise, which is fixed in the joint analysis;
(iv) the prior on the \ac{SSB} jerk, which sets the Occam penalty: we varied it, as discussed in section~\ref{sec:robustness}, but the joint noise and signal analysis keeps the isotropic Gaussian; and
(v) known or potential foreground jerks, which are tabulated in table~\ref{tab:foregrounds}.

Detection is also limited by the freedom of the noise model.
The common process can fit an \ac{SSB} jerk signal as discussed in section~\ref{sec:factorised}, so the joint signal and noise analysis detects a jerk much less readily than a search with fixed noise would suggest.
A common process forced to have the Hellings--Downs correlation of a \ac{GWB} would have less freedom to do this.

None of the foreground sources that we considered reaches the limit, although a ninth planet near perihelion would have the largest effect.
For the median orbit of \citet{brown_orbit_2021} (6.2 Earth masses, semi-major axis 380~au and perihelion 300~au) its jerk is greatest at its perihelion, about $\Planetninefactor$ times below the limit; a planet of 5 Earth masses on a circular orbit of radius 500~au~\citep{fienga_new_2020} would give about eight times less.
Either orbital period, several thousand years or more, is much longer than the data span, so the jerk would be effectively constant.

For nearby stars we apply equation~\ref{eq:jerk} to approximate masses, distances, and velocities, treating each multiple system as a single mass.
\textit{Gaia}'s fourth data release provides much more precise astrometry for most of these stars~\citep{gaia_dr4_neareststars_2026}, but their jerks are so far below the limit that these approximate values suffice.
The Galactic term is that of a circular orbit, $v_c^3/R_0^2$, where $v_c=236\,\kilo\meter\,\second^{-1}$ is the circular speed~\citep{reid_parallaxes_2019} and $R_0=8.18\,\mathrm{kpc}$ the distance of the Sun from the Galactic centre~\citep{gravity_distance_2019}, neglecting the Sun's motion relative to that orbit.

\begin{table}
  \caption{Estimated \ac{SSB} jerks from known and hypothetical foreground sources, compared with the median 95\% upper limit of the joint analysis, $\Jlim{joint}{med}\e{-22}\,\meter\,\second^{-3}$.\label{tab:foregrounds}}
  \centering
  \setlength{\tabcolsep}{3pt}% : narrowed to fit the added row
  \small\begin{tabular}{lcc}
    Source                                   & Jerk ($\meter\,\second^{-3}$) & Fraction of limit \\ \hline
    {Ninth planet ($6.2\,M_\oplus$, 300 au)} & {$5.2\e{-23}$}                & {$0.16$}          \\
    Ninth planet ($5\,M_\oplus$, 500 au)     & $6.3\e{-24}$                  & {$2.0\e{-2}$}     \\
    Galactic rotation                        & $2.1\e{-25}$                  & {$6.5\e{-4}$}     \\
    $\alpha$ Cen AB                          & $1.8\e{-25}$                  & {$5.7\e{-4}$}     \\
    Barnard's star                           & $2.8\e{-26}$                  & {$8.8\e{-5}$}     \\
    61 Cyg AB                                & $2.2\e{-26}$                  & {$6.9\e{-5}$}     \\
    Lalande 21185                            & $1.9\e{-26}$                  & {$6.0\e{-5}$}     \\
    Sirius AB                                & $1.6\e{-26}$                  & {$5.0\e{-5}$}     \\
    Proxima Cen                              & $1.3\e{-26}$                  & {$4.0\e{-5}$}     \\
    Procyon AB                               & $4.8\e{-27}$                  & {$1.5\e{-5}$}     \\
    Wolf 359                                 & $1.9\e{-27}$                  & {$6.0\e{-6}$}     \\
  \end{tabular}
\end{table}

\section{Conclusion}\label{sec:conclusion}

We find no evidence for a \ac{DCO} in the Solar System's neighbourhood, using the signal imprinted in pulsar \acp{TOA} by the jerk of the \ac{SSB}, in data from \Npsr{} pulsars of the IPTA second data release.
With the noise of every pulsar sampled jointly with the \ac{SSB} jerk signal, we exclude, at 95\% credibility and for the median direction on the sky, a $1\,\Msol$ \ac{DCO} on a radial approach at $100\,\mathrm{km\,s^{-1}}$ within about $\Dexcl{1}{100}\,\parsec$; at fixed speed this distance scales as the cube root of the mass.

Standard population models make a \ac{DCO} this close improbable a priori: there is a probability of about $\Pnearby$ that the nearest one is expected to lie at a distance around $10\,\parsec$ to $20\,\parsec$.
However, given the consequences of such an encounter, we believe it is worthwhile to perform the direct search presented here.

Because the \ac{SSB} jerk depends on the object's motion, the limit can also be expressed as a time: a $1\,\Msol$ object approaching at $100\,\mathrm{km\,s^{-1}}$ would, to the same level of credibility, need at least $\Tarr{1}{100}$ years to arrive (see table~\ref{tab:notice} for other cases).
Timing data of equal sensitivity would detect such an object from $\Pdet\%$ of directions once it came within $\Dhor{odds}$--$\Dhor{cal}\,\mathrm{pc}$, giving $\Thor{odds}$--$\Thor{cal}$ years of warning.

There are other methods by which such an object might be identified, and some of these would feasibly allow such a massive object to be identified at a greater distance.
Several, however, rely on an electromagnetic signal being detected from the object: in the case of \acp{BH} this relies on the correct conditions being present in its environment to permit the production of emission from accretion~\citep{2002MNRAS.334..553A,tsuna_radio_2019,murchikova_observability_2025}; for \acp{NS} direct emission relies on the object being hot enough to radiate at an observable wavelength~\citep{1991A&A...241..107T,2000PASP..112..297T}.
All-sky searches for continuous gravitational waves would have detected a rotating \ac{NS} within ${100\,\text{pc}}$ of the Earth emitting at $200\,\mathrm{Hz}$ if its ellipticity exceeded about $3\times10^{-7}$~\citep{abbott_all-sky_2022}.
Luminous objects have much better prospects for direct observation, however, especially with the advent of large-scale surveys such as \ac{LSST}~\citep{ivezic_lsst_2019}.

Methods which may imply the presence of a compact object through its effect on the observation of other sources can also provide promising approaches to detection.
Microlensing has particularly strong prospects for the identification of isolated \acp{BH}, having already proven itself by making the first detection of such an object~\citep{sahu_isolated_2022}.
The fourth \textit{Gaia} data release has now produced an all-sky sample of lenses with mass estimates, including candidate isolated \acp{NS} and \acp{BH}~\citep{wyrzykowski_dr4_microlensing_2026}, extending earlier searches for dark lenses~\citep{wyrzykowski_constraining_2020}.
The range of this method is limited only by the availability of lines of sight to surveyed stars; a lensing \ac{BH} can be detected anywhere along the \ac{LOS}.
However, the method depends both on a suitable \ac{LOS} and on observations being made over a suitable time period to observe the lensing effect.

The nearest of the new \ac{NS}-mass lens candidates, and the nearest of the dormant \acp{BH} found in binaries in the same release~\citep{gaia_dr4_blackholes_2026}, lie at a distance of hundreds of parsecs: hundreds to thousands of times further than the distances within which this method can exclude objects of their masses.
The two approaches are therefore complementary: \textit{Gaia} finds objects across a large volume where chance provides a companion or an alignment, whereas pulsar timing responds to a sufficiently massive, nearby, and moving object wherever it lies on the sky, whatever its luminosity.

\section*{Acknowledgements}
The authors wish to thank Matthew Pitkin for direction towards a number of references relating to this work, and Joe Romano for an enlightening discussion.
DW and GW are supported under Science and Technology Facilities Council (STFC) grant UKRI2487.
The authors acknowledge the use of the LLM tool Claude during preparation of this manuscript; however, any outputs from the model have been edited appropriately by the authors.
The analysis presented in this work relied on various software packages, including
\texttt{numpy}~\citep{harris2020array},
\texttt{scipy}~\citep{virtanen2020scipy},
\texttt{astropy}~\citep{astropy2013,astropy2018,astropy2022},
\texttt{PINT}~\citep{luo2021pint,susobhanan2024pint},
\texttt{TEMPO2}~\citep{hobbs2006tempo2,edwards2006tempo2},
\texttt{enterprise}~\citep{ellis2020enterprise},
\texttt{PTMCMCSampler}~\citep{ellis2017ptmcmc},
\texttt{asimov}~\citep{williams2023asimov},
\texttt{HTCondor}~\citep{thain2005condor}, and
\texttt{matplotlib}~\citep{Hunter:2007}.

\section*{Data Availability}
The second data release of the \ac{IPTA} is publicly available at \url{https://gitlab.com/IPTA/DR2}.
The data products of this analysis, including the chains of the joint analysis, the injection and sensitivity studies, and the code which makes the figures, are to be released on Zenodo (\href{https://doi.org/10.5281/zenodo.24280067}{doi:10.5281/zenodo.24280067}).

\bibliographystyle{mnras}
\bibliography{bibliography/compact-detection}
\label{lastpage}
\end{document}